\documentclass[conference]{IEEEtran}
\usepackage[T1]{fontenc}
\usepackage[english]{babel}
\usepackage[letterpaper,left=1.02in,right=1.02in,top=1.02in,bottom=1.06in,includefoot,footskip=18pt]{geometry}
\usepackage{amsmath,amssymb}
\usepackage[final]{graphicx}
\usepackage{booktabs,tabularx,array}
\usepackage{cite}
\usepackage{url}
\usepackage[hidelinks]{hyperref}
\hypersetup{
  pdftitle={From Predictive Evidence to Ethical Judgment: A Retrospective Audit of Automobile Insurance Models},
  pdfauthor={Michelle L. Wu},
  pdfsubject={Retrospective model evaluation and normative governance in insurance},
  pdfkeywords={insurance AI, algorithmic fairness, explainability, normative ethics, governance}
}

\title{From Predictive Evidence to Ethical Judgment: A Retrospective Audit of Automobile Insurance Models}
\author{\IEEEauthorblockN{Michelle L. Wu}}

\author{
    \IEEEauthorblockN{Michelle L. Wu}
    \IEEEauthorblockA{
        Email: \href{mailto:YOUR_EMAIL}{mlwu@andrew.cmu.edu}
    }
}

\begin{document}
\pagestyle{plain}
\maketitle
\thispagestyle{plain}
\begin{abstract}
Insurance AI raises questions about consent, discrimination, explainability, and institutional responsibility. This paper develops five ethical standards through Kantian, utilitarian, and Rawlsian perspectives and connects empirical evidence to proposed decisions and accountable roles. A retrospective automobile-insurance audit examines 10,301 deduplicated records, including 3,091 held-out records and 800 positive claim labels. CatBoost and logistic regression achieve AUCs of 0.8116 and 0.8104, with a paired difference of 0.0012 (95\% interval [-0.0086, 0.0111]). At threshold 0.5, their known-age equalized-odds gaps are 0.4274 and 0.1346. Conservative simultaneous bounds for the difference include zero, while an exploratory candidate-identifier split reduces the disparity contrast to 0.0201. A supplemental Gamma model achieves conditional-amount RMSE of 7,617.91 versus 7,635.53 for the mean baseline, with uncertain improvement. Under a hypothetical service policy with zero invitation cost and positive false-positive cost, the break-even error-cost ratio is 48/19; paired intervals at both examined ratios include zero. Public dataset matching improves traceability while leaving original collection conditions and reuse permissions unverified. Mathematical allocation, fairness, and uncertainty formulations are presented as proposed extensions. The contribution is a reproducible retrospective audit and an explicit framework connecting bounded predictive evidence to ethical judgment, without asserting prospective forecasting, causal discrimination, or demonstrated governance effectiveness.
\end{abstract}

\begin{IEEEkeywords}
Insurance AI, normative ethics, algorithmic fairness, explainability,
model governance, retrospective evaluation.
\end{IEEEkeywords}

\section{Introduction} \label{sec:intro}
Insurance prediction systems can classify a recorded claim indicator and estimate a recorded claim amount, providing inputs that an institution might use in risk assessment or operational planning. This paper examines those two statistical tasks in a supplied automobile-claims dataset. The observation period and feature timestamps are undocumented, so the analysis evaluates association with recorded outcomes; it does not establish the ability to predict a future claim from information available beforehand. Fraud detection, pricing, and claim-adjudication outcomes are outside the observed data. Connecting a statistical output to any of those decisions requires an explicit account of the intended action and its consequences.

That connection raises questions about consent, discrimination, explanation, and institutional responsibility. Insurance research distinguishes risk differentiation from direct and indirect discrimination~\cite{lindholm2022pricing}, while political philosophy shows why choosing a fairness measure involves a normative judgment~\cite{binns_fairness_ml}. Governance guidance, including the NIST AI Risk Management Framework and the NAIC model bulletin, emphasizes documentation, risk management, and accountability~\cite{tabassi2023airmf,naic2023bulletin}. These sources inform the proposed standards; the paper does not determine legal compliance in an identified jurisdiction.

Two research questions organize the analysis. \textit{RQ1: What do baseline comparisons, uncertainty estimates, age-group audits, and model explanations establish about the recorded-outcome prediction tasks?} \textit{RQ2: How can those findings and their limitations be translated into reviewable institutional decisions under competing ethical commitments?} The first question is addressed empirically. The second is addressed through a stated normative-analysis procedure, a review of unmet prerequisites, and an explicitly hypothetical conflict case; the procedure's practical effectiveness remains to be tested.

The contribution has three parts. First, a retrospective methodological audit reconstructs the supplied modeling workflow with shared partitions, training-fitted preprocessing, transparent baselines, and explicitly scoped uncertainty. Second, five ethical standards connect evidence, unresolved requirements, proposed decisions, and accountable roles. Third, worked reviews supply a populated, artifact-linked decision record whose cost and feasibility conditions can be checked. They demonstrate why neither a small ranking advantage nor a smaller observed disparity suffices to recommend deployment, and how an explicitly hypothetical action and accepted cost assumptions can change the conditional comparison. These are contributions in audit practice and normative synthesis. The models, fairness measures, explanation method, and mathematical tools are established methods.

The audited materials are the supplied dataset, feature
dictionary, and \texttt{insurance\_model.ipynb}. The evaluation
implementation, including \texttt{insurance\_model\_corrected.ipynb}
and \texttt{run\_analysis.py}, is distinguished from those
source artifacts in the retained versioned research materials.
The associated manifest, input fingerprints, partition records,
and generated reports identify the implementation behind
the findings. These computational materials are available
upon reasonable request, as described in the Data and Code
Availability section. This is a retrospective reconstruction
on previously examined data. Generalization to an identified
population or a future-outcome task would require
appropriate external or prospective evidence.

The author reports receiving the supplied file through the Carnegie Mellon University (CMU) 46-898 course handout. Separately, a public Kaggle version of \textit{Car Insurance Claim Data} matches all 10,302 supplied rows and 25 shared fields, in order, after normalization of monetary formatting~\cite{xiaomengsun2018_car_insurance}. This identifies an equivalent public distribution, not its original collector or permission chain. Original collection conditions, population, currency, outcome period, and real-versus-synthetic status remain unverified; the public record lists its license as ``Unknown.'' Course acquisition and public availability do not by themselves establish reuse authorization or deployment validity.

Existing governance guidance, documentation tools, and insurance research provide complementary foundations for this review. Table~\ref{tab:framework-comparison} distinguishes their established contributions from the role of the present case study. NIST and NAIC already address responsibilities, context, risk management, and review; model cards and datasheets already connect technical documentation with ethical questions~\cite{tabassi2023airmf,naic2023bulletin,mitchell2019modelcards,gebru2021datasheets}. The proposed procedure uses these resources rather than claiming to introduce those requirements.

\begin{table*}[ht]
\centering\small
\caption{Relationship to existing guidance and research. The comparison identifies complementary roles; it does not claim that the present procedure is superior to, or a substitute for, these resources.}
\label{tab:framework-comparison}
\setlength{\tabcolsep}{4pt}
\renewcommand{\arraystretch}{1.14}
\begin{tabularx}{\textwidth}{@{}>{\raggedright\arraybackslash}p{0.19\textwidth}>{\raggedright\arraybackslash}X>{\raggedright\arraybackslash}X@{}}
\toprule
Resource & Established contribution & Role in the present paper \\
\midrule
NIST AI RMF~\cite{tabassi2023airmf} & Voluntary, sector-agnostic functions---Govern, Map, Measure, and Manage---address context, responsibilities, risk tolerance, measurement, and review. & Applies these concerns to a specific audit by recording an empirical finding, the normative premise for a response, its accountable owner, and evidence still required. \\
\addlinespace[0.35em]
NAIC model bulletin~\cite{naic2023bulletin} & Describes expectations for an insurer's written AI-systems program, risk-proportionate controls, governance, testing, and regulatory documentation. & Informs the proposed insurer review responsibilities. The case study neither determines the bulletin's applicability in a jurisdiction nor establishes compliance with it. \\
\addlinespace[0.35em]
Model cards~\cite{mitchell2019modelcards} & Model reporting covers intended uses, disaggregated evaluation, ethical considerations, caveats, and recommendations. & Supplies model-level evidence for the review; the worked cases make explicit why particular findings support different conditional decisions. \\
\addlinespace[0.35em]
Datasheets~\cite{gebru2021datasheets} & Dataset documentation examines motivation, composition, collection, consent, uses, distribution, and maintenance. & Separates the reported acquisition route and verified public content match from unresolved collection conditions and permissions. \\
\addlinespace[0.35em]
Insurance fairness study~\cite{israni2026_dual_evaluation} & Compares generalized linear, regularized linear, and tree-based methods on two public motor-insurance datasets, including pricing performance, fairness, and SHAP explanations. & Adds a retrospective implementation audit and explicit ethical reasoning about its evidence. It introduces neither a new fairness measure nor a validated pricing policy. \\
\addlinespace[0.35em]
Insurance welfare analysis~\cite{huang2026_welfare} & Models prices, demand, insurer profit, and consumer welfare under pricing constraints in simulated insurance markets. & Clarifies the additional quantities needed for a welfare claim. The hypothetical error-cost illustration below provides transparent arithmetic, not a competing estimate of market welfare. \\
\bottomrule
\end{tabularx}
\end{table*}

The proposed contribution is thus a worked, inspectable review record: reconstructed results are linked to explicit Kantian, utilitarian, and Rawlsian reasons, feasible alternatives, responsible roles, and unresolved disagreement. The cases in Section~\ref{sec:practical} show how a decision depends on both evidence and an accepted normative premise. They do not establish that this procedure improves institutional decisions relative to existing guidance. Evaluating that claim would require a separate comparison of actual review practices and outcomes. The present data also lack prices, demand, and policyholder outcomes, so the welfare reasoning remains explicitly conditional.

The paper proceeds from ethical challenges to standards, normative justification, practical implications, and empirical results. The appendix retains counterarguments and portfolio-allocation, model-predictive-control, fairness-constraint, residual-variance, and prediction-interval formulations as conceptual extensions. Their assumptions and missing application inputs delimit what they can contribute; no implemented insurance policy or governance intervention is evaluated.

\section{Ethical Challenges} \label{sec:challenges}

The central challenge is to determine when personal and behavioral information can legitimately inform an institutional action that affects policyholders. A prediction is only one component of that process. The same classification error can have different consequences when used for aggregate planning, a price change, or an individual investigation. Ethical evaluation therefore requires a specified use, affected parties, and a plausible account of benefit and harm.

The first challenge is data consent. The content-matched public distribution improves traceability, but the original collection circumstances remain unresolved. The supplied file therefore does not establish whether individuals provided the records or authorized this use. Where consent is the asserted basis, our proposed standard requires it to be informed, specific, and meaningfully revocable. Ambiguous notices can impede understanding~\cite{reidenberg2016_ambiguity}. If another basis is asserted, its scope and safeguards require explicit review. Possession of a file establishes neither permission nor the adequacy of the conditions under which it may be used.

The second challenge is discrimination and disparate impact. Income, education, urbanicity, and occupation may convey information relevant to risk and, depending on the population, information about socially salient or restricted attributes~\cite{lindholm2022pricing}. The supplied data do not verify those relationships or establish \texttt{URBANICITY} as a ZIP-code proxy. A disparity in an observed prediction rate is a reason to investigate its mechanism and consequences. Evidence about the relevant comparison group and downstream action is needed to determine whether it reflects an objectionable burden. Feature importance alone cannot establish that conclusion.

The third challenge is explainability and accountability. Ensembles and neural networks can require specialized analysis to communicate their behavior~\cite{linardatos2020_explainableai}. A customer contesting a decision needs information about the actual reason for the action, the scope for correction, and the person or function responsible. Model explanations can inform this process, but an attribution to a feature does not by itself explain an institutional policy or establish an effective remedy. Documentation and an accessible challenge process therefore belong alongside technical interpretation~\cite{mitchell2019modelcards,tabassi2023airmf}.

Together, these challenges motivate standards for the whole decision process. Their purpose is to make permissions, reasons, evidence, and responsibilities reviewable. Regulatory compliance and stakeholder trust may be relevant consequences, but neither is measured by the present case study.

\section{Ethical Standards for Predictive Modeling in Insurance}
\label{sec:standards}

We propose five standards informed by normative ethics, fairness research, and documented AI-governance practices~\cite{binns_fairness_ml,mitchell2019modelcards,tabassi2023airmf}. Public commentary on institutional incentives motivates scrutiny of whose interests deployment serves~\cite{chiang2023_mckinsey_ai}; it is contextual argument rather than empirical evidence for a control's effectiveness. The standards are reasoned institutional proposals whose implementation must be justified for the intended use. Table~\ref{tab:standards-evidence} maps the present evidence to proposed decisions and accountable roles; it does not report an enacted governance process.

\subsection{Consent Integrity}

Where consent authorizes the use, it should be \textit{meaningful, revocable, and specific}. The institution should explain the purpose and available choices, assess understanding, and state the practical consequences and limits of withdrawal. Reidenberg et al.'s analysis of privacy-policy ambiguity supports examining what a notice communicates instead of treating acceptance as proof of understanding~\cite{reidenberg2016_ambiguity}. Respect for autonomy supplies a normative reason for this scrutiny~\cite{kant2012groundwork}.

Legacy data require a review of provenance, authorized purposes, and applicable restrictions. Hypothetical consent and the value added by processing are arguments to examine; neither supplies evidence of actual permission or eliminates privacy interests. An alternative asserted basis must be documented with its scope and safeguards. In this study, unresolved collection and permission evidence remains a barrier to an operational recommendation despite identification of the public distribution. It is not converted into a finding that consent was obtained or violated.

\subsection{Fairness Auditing}

Audits should disaggregate performance by decision-relevant groups when their use is authorized and sample sizes support interpretation. Candidate criteria include demographic parity, true-positive-rate parity (statistical equal opportunity), false-positive-rate parity, and predictive parity~\cite{hardt2016opportunity}. Calibration and error-rate requirements can conflict under specified conditions, including differing prevalence and imperfect predictions~\cite{chouldechova2017fair,kleinberg2017tradeoffs}. A review should state the selected criterion, threshold, denominators, uncertainty, and the harm it is intended to detect.

Proxy concerns additionally require evidence about the attribute, population, and decision pathway. Constraint-based learning and other mitigation methods can be evaluated~\cite{zafar2017fairness,agarwal2018reductions}, but a large disparity or SHAP attribution does not identify the appropriate intervention. Threshold changes, adversarial approaches, and alternative features require separate validation against a justified objective. Disaggregated evidence can support a Rawlsian inquiry into institutions and disadvantage; it does not establish distributive justice by satisfying a numerical parity condition~\cite{rawls1999justice,binns_fairness_ml}.

\subsection{Transparency and Explainability}

Consequential deployment should provide explanations appropriate to its audience and actual decision. Global and local tools such as SHAP can support model review; an interpretable model may communicate relevant behavior more directly~\cite{lundberg2017shap,linardatos2020_explainableai}. Explanations should distinguish model behavior, the institutional rule that uses the output, and the reasons for a particular action. Counterfactual explanations require additional checks on feasible changes, immutable attributes, and whether an action would achieve the claimed result~\cite{ustun2019recourse}.

This standard supports informational autonomy and the ability to contest a decision. Fidelity, comprehension, and usefulness require evaluation for the intended audience. Availability of an explanation establishes none of those outcomes by itself. The present SHAP analysis describes a fitted model; its effects on understanding, recourse, or policyholder welfare remain unmeasured.

\subsection{Governance and Documentation}

An institution should assign an accountable ethics and model-risk review function with authority over data provenance, intended uses, validation, updates, and exceptions. Versioned documentation should record data justification, preprocessing, hyperparameters, partitions, results, limitations, changes, and responsible owners~\cite{mitchell2019modelcards,gebru2021datasheets,tabassi2023airmf}. Reproducible computation makes a result inspectable, while decision records make clear why it was considered sufficient or insufficient for a particular use.

The function must also have authority to require further evidence or suspend a use. A completed checklist cannot establish adequate validation. For this audit, the retained research records separate observed results, retrospective implementation changes, and proposed extensions; no committee decision or successful operational control is asserted.

\subsection{Human Oversight and Recourse}

We propose that decisions materially affecting access to insurance be reviewable by trained people with relevant information and authority to intervene. The institution should provide an accessible route to correction and challenge, specify who can change a decision, and record the grounds for overrides. Classifying a recorded claim indicator is distinct from deciding whether an actual submitted claim should be paid. A model explanation therefore cannot substitute for reasons governing adjudication.

Substantiated appeals and recurring complaints should trigger investigation and, when warranted, re-auditing. Review quality, delay, override reasons, and resulting outcomes should be monitored. These requirements preserve the original concern with procedural fairness while making clear that human involvement alone does not establish a fair or effective remedy.

\begin{table*}[ht]
\centering
\caption{Proposed evidence-to-decision mapping. Roles describe responsibilities to assign in an institution; the decisions and controls have not been implemented or validated in this study.}
\label{tab:standards-evidence}
\footnotesize
\setlength{\tabcolsep}{4pt}
\renewcommand{\arraystretch}{1.12}
\begin{tabularx}{\textwidth}{@{}>{\raggedright\arraybackslash}p{0.14\textwidth}>{\raggedright\arraybackslash}X>{\raggedright\arraybackslash}X>{\raggedright\arraybackslash}p{0.14\textwidth}@{}}
\toprule
Standard & Evidence available in this audit & Proposed decision and remaining requirement & Accountable role \\
\midrule
Consent integrity & Content-matched public distribution and supplied dictionary; original collection conditions, population, and permissions remain unverified. & Defer an operational recommendation until collection context, permitted purposes, and the asserted basis for use can be reviewed. & Data steward and designated privacy reviewer \\
Fairness auditing & Age-group counts, prevalence, errors, and uncertainty at stated operating points. & Investigate consequences for a specified use; justify comparison groups and error costs before selecting a disparity criterion or mitigation. & Independent model-validation function \\
Transparency and explainability & Native SHAP descriptions and model comparisons; no comprehension or recourse study. & Use explanations as review evidence; assess fidelity, audience understanding, and feasibility before offering a remedy. & Model owner and customer-communication function \\
Governance and documentation & Versioned workflow, input fingerprints, partition records, and saved results. & Require an intended-use record, verified inputs, independent validation, decision rationale, and monitoring triggers. & Accountable model-risk review function \\
Human oversight and recourse & No observed approvals, appeals, overrides, or policyholder outcomes. & Design review authority, correction routes, and outcome monitoring, then evaluate their accessibility and effects. & Operational decision owner and appeals function \\
\bottomrule
\end{tabularx}
\end{table*}

\section{Normative Evaluation of Ethical Standards} \label{sec:norm-eval}

The analysis uses Kantian ethics, utilitarianism, and Rawlsian justice to examine duties, consequences, and institutional distribution~\cite{kant2012groundwork,mill1863utilitarianism,rawls1999justice}. These perspectives are selected for their complementary questions, not as an exhaustive taxonomy or a consensus among moral theories. The interpretations below provide reasons for and possible objections to the proposed standards.

\paragraph{Normative-analysis procedure}
For each standard, we first distinguish the empirical finding from the normative premise needed to justify a response. We then ask whether the response respects affected persons, how its anticipated benefits and burdens are distributed, and what it means for those facing disadvantage. We identify convergence, conflict, and missing evidence, and translate the remaining obligations into a proposed decision and accountable role. The counterarguments in Appendix~\ref{sec:appendix} test objections concerning consent, market-based choice, parity, and governance costs. This procedure is a structured interpretive analysis; its institutional effectiveness requires stakeholder and implementation evaluation.

\subsection{Kantian Ethics: Deontological Perspective}

Deontology emphasizes duties, intentions, and principles that can be justified beyond a convenient outcome. A Kantian interpretation of consent integrity asks whether individuals are treated as agents whose purposes and choices matter, rather than merely as resources for prediction. It supports scrutiny of discriminatory treatment and asks whether the reasons for using personal information could be justified to those affected. A predictive correlation supplies descriptive evidence, not that justification~\cite{kant2012groundwork}.

Opportunities to question and correct consequential actions can express respect for persons when people have meaningful information and access to review. Neither a signature nor the presence of a human reviewer is sufficient evidence of that respect. This perspective can reject a proposed use despite an anticipated aggregate gain; it does not derive a particular statistical fairness metric or universal consent rule from prediction accuracy.

\subsection{Utilitarianism: Consequentialist Perspective}

Utilitarianism assesses actions through their consequences for overall well-being~\cite{mill1863utilitarianism}. From this perspective, fairness auditing, explanations, and oversight require comparison of their expected benefits, costs, and unintended effects across affected parties. Distributional reporting can reveal burdens concealed by an aggregate average, while comprehension and outcome studies can test whether explanations enable correction. The costs of review are part of the assessment and are not automatically outweighed.

Predictive accuracy and insurer profit are incomplete welfare measures: they omit policyholder access, burdens of mistakes, review costs, and other consequences. Welfare analysis in insurance therefore requires an explicit decision and behavioral model, as illustrated by work that models both prices and demand~\cite{huang2026_welfare}. The present dataset supports error measurement but supplies neither those variables nor a justified conversion of errors into utility. It cannot establish a welfare gain from a model or governance intervention.

\subsection{Rawlsian Justice: Rights-Based Perspective}

A Rawlsian approach examines the justice of institutions and the distribution of benefits and burdens. The difference principle directs attention to the position of the least advantaged~\cite{rawls1999justice}. Disaggregated metrics can identify questions for that inquiry, but an age group with a high error rate is not automatically the least advantaged group. Rawlsian fair equality of opportunity is also broader than the statistical criterion called equal opportunity. Evidence about disadvantage, access, and institutional effects is needed to connect them.

Documentation and revisability can support that examination by exposing the reasons and consequences of institutional rules. They do not, by themselves, demonstrate a just distribution. A change that equalizes a prediction rate may leave a disadvantaged population worse off if its actual access or burden changes adversely. The relevant assessment must therefore follow the decision's consequences beyond model outputs~\cite{binns_fairness_ml}.

\paragraph{Resolving a proposed decision}
Our proposed review procedure separates explicit constraints from tradeoffs that require judgment. The review owner first records applicable requirements established for the jurisdiction and use, together with any institutionally adopted commitments that the review will treat as non-negotiable. Their authority and rationale must be stated; this paper does not invent a legal prohibition or claim that all three theories select the same constraints. A candidate that fails an applicable constraint is revised or withheld from the proposed use instead of receiving compensating credit for higher AUC.

For candidates that meet those constraints, the review compares predictive errors, affected interests, burdens, uncertainty, and feasible alternatives. Error costs and acceptable tradeoffs must be justified in relation to the intended action. Unmeasured consequences are recorded as unresolved, and disagreements and escalation routes are documented. If the evidence cannot support a defensible comparison, the outcome is a request for specified evidence or a deferred operational recommendation. This procedure operationalizes ethical disagreement without claiming that one numerical score resolves it.


To make the procedure reusable, we specify a versioned decision record. The
review first fixes the proposed action, affected parties, target, population,
and evaluation version. It then separates constraints with a stated authority
from negotiable objectives, links each empirical premise to an identified
artifact, and records the normative assumptions needed to interpret that
evidence. Feasible alternatives are compared under those assumptions, with
uncertainty and distributional objections retained. Finally, the accountable
owner records a conditional choice, a revision, or a deferral, together with
dissent and the evidence or assumption changes that would reopen the decision.
Unknown fields remain explicit; a completed record is not proof that its
decision is justified. This specification applies existing documentation and
governance practices~\cite{tabassi2023airmf,mitchell2019modelcards}; its
demonstrated property here is traceability of the worked reasoning, not
improved institutional outcomes.

\section{Practical Implications} \label{sec:practical}

The standards imply responsibilities for deployment review, monitoring, communication, and oversight. Table~\ref{tab:standards-evidence} distinguishes what the case study supplies from what an institution would still need. The following worked reviews apply the proposed procedure to observed model comparisons and an explicitly hypothetical service decision. They are analytical examples, not recorded decisions by an insurer.

\subsection{Deployment Strategy}

We call the review of the actual supplied evidence R0. Suppose a model-risk review function is asked to recommend a model for an insurance use that has not yet specified its action or error costs. Section~\ref{sec:results-discussion} reports CatBoost AUC $0.8116$ and logistic-regression AUC $0.8104$ on the shared holdout. The paired difference is $0.0012$, with a 95\% interval of $[-0.0086,0.0111]$. At threshold $0.5$, the equalized-odds gaps among the four observed-age groups are $0.4274$ and $0.1346$, respectively; missing age is audited separately. The AUC comparison does not establish superiority or equivalence. The smaller disparity is a point comparison at one operating threshold, whose relevance depends on the decision and group harms; it does not establish logistic regression as the ethically preferred model. The small age strata also constrain interpretation.

Applying the procedure, the data steward records the matched public distribution and seeks the still-missing collection, permission, population, outcome-period, and prospective-feature evidence. The operational owner must define how a score would change an action and whose outcomes matter. The validation function must assess relevant error costs, calibration, subgroup uncertainty, and performance on data appropriate to the proposed use. Any operating threshold should be chosen using development data and the justified decision objective, then assessed on appropriate independent evaluation data. The threshold $0.5$ used here is an audit convention, not a validated institutional rule.

\begin{figure}[ht]
\centering
\includegraphics[width=0.94\linewidth]{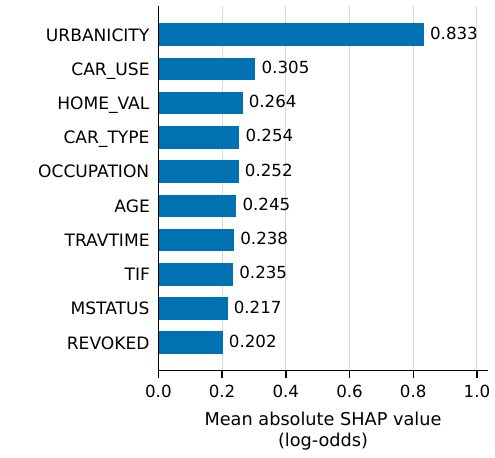}
\caption{Top ten features by mean absolute native SHAP contribution for the audited CatBoost classifier, in log-odds units on the holdout.}
\label{fig:top-features}
\end{figure}

The proposed outcome is to retain logistic regression as a transparent comparator, continue comparative validation, and defer a deployment recommendation. This follows from the unresolved prerequisites and uncertain tradeoffs. The supplemental candidate-ID split materially narrows the between-model disparity contrast, further qualifying the comparison (Section~\ref{sec:supplement-results}). The amount-model results reinforce the need for simple comparators: the training mean and median outperform the three primary learned conditional-amount models on their corresponding losses; the added Gamma comparator supplies a smaller RMSE point estimate with uncertain improvement over the mean baseline. Additional complexity therefore needs evidence for the intended purpose. SHAP can inform model review, as illustrated in Figure~\ref{fig:top-features}, while leaving permission, decision costs, and institutional consequences unresolved.

\paragraph{A hypothetical conflict after prerequisites are met}
The preceding review R0 defers a decision because basic requirements are unresolved. We call the following hypothetical review R1. To examine a harder choice, suppose instead that an institution has established data permissions, the relevant population and observational unit, a defined outcome horizon, prospective feature availability, and adequate validation for a specified service use. These are assumptions of this example, not findings about the supplied dataset. Suppose a positive score classification triggers an optional invitation to assistance with claim-related documentation. Ordinary service and the right to submit a claim remain available regardless of the score. The action does not alter premiums, eligibility, adjudication, or a fraud assessment.

In this imagined use, an unnecessary invitation can consume attention and staff time or cause concern; failing to invite a person who could benefit can leave a service opportunity unmet. The recorded claim indicator does not measure either consequence. We reuse its observed confusion counts solely to make the conditional reasoning transparent. At threshold $0.5$, logistic regression has $(TP,FP,FN,TN)=(347,161,453,2130)$, while CatBoost has $(366,209,434,2082)$. These imply 508 and 575 positive classifications. CatBoost has 19 fewer false negatives and 48 more false positives in aggregate; these net differences do not imply that one model's identified records are a subset of the other's. The first loss comparison is conditional on both policies being feasible; invitation capacity is examined separately below.


Assign hypothetical, nonnegative error penalties $c_{\mathrm{FP}}$ and
$c_{\mathrm{FN}}$, and a separate per-invitation cost $c_R$. Correct
classifications have zero \emph{error} penalty, while $c_R$ applies to every
invitation and is excluded from the error penalties to avoid double-counting.
All three are stipulated unitless values, not measured money, utility, or
welfare. For two fixed policies on the same labeled cohort, let $\Delta TP$
and $\Delta FP$ denote the second policy's counts minus the first's.
Because their positive-label total is the same, $\Delta FN=-\Delta TP$ and
the difference in invitation counts is $\Delta TP+\Delta FP$. Hence
\[
\begin{aligned}
\Delta L^{\mathrm{hyp}}
 &=\Delta FP\,c_{\mathrm{FP}}-\Delta TP\,c_{\mathrm{FN}}\\
 &\quad+(\Delta TP+\Delta FP)c_R.
\end{aligned}
\]
For the observed CatBoost-minus-logistic comparison,
\[
\begin{aligned}
L^{\mathrm{hyp}}_{\mathrm{LR}}
 &=161c_{\mathrm{FP}}+453c_{\mathrm{FN}}+508c_R,\\
L^{\mathrm{hyp}}_{\mathrm{CB}}
 &=209c_{\mathrm{FP}}+434c_{\mathrm{FN}}+575c_R,\\
\Delta L^{\mathrm{hyp}}
 &=48c_{\mathrm{FP}}-19c_{\mathrm{FN}}+67c_R.
\end{aligned}
\]
CatBoost has the lower point score exactly when
$19c_{\mathrm{FN}}>48c_{\mathrm{FP}}+67c_R$; equality gives a tie, and
reversing the inequality favors logistic regression. This statement applies
throughout the nonnegative cost domain, including $c_{\mathrm{FP}}=0$;
when all three costs are zero, both scores are zero. It does not imply an
ethical preference or a population-level loss ordering.

With $c_R=0$ and $c_{\mathrm{FP}}>0$, the equality reduces to the
break-even ratio $c_{\mathrm{FN}}/c_{\mathrm{FP}}=48/19\approx2.526$.
At $c_{\mathrm{FP}}=1$ and $c_R=0$, setting $c_{\mathrm{FN}}=2$ gives
scores 1,067 for logistic regression and 1,077 for CatBoost; setting
$c_{\mathrm{FN}}=3$ gives 1,520 and 1,511. Dividing both scores by 3,091
leaves the ordering unchanged. At $c_{\mathrm{FP}}=1$ and
$c_{\mathrm{FN}}=3$, an additional invitation cost above
$9/67\approx0.1343$ reverses the ordering; equality ties. These are
point-count sensitivities. Benefits of assistance, individual differences in
burden, and a justified conversion from recorded claim errors to service
consequences are not estimated. An optimal operating threshold or welfare
improvement does not follow from this arithmetic.

A capacity limit is a separate feasibility condition. For an integer budget
of $B\geq0$ invitations across these 3,091 records, the fixed threshold-0.5
policies require 508 slots for logistic regression and 575 for CatBoost.
Both fit when $B\geq575$; only logistic regression fits when
$508\leq B<575$; neither fits when $B<508$. A lower point loss cannot
make an infeasible policy feasible. These counts refer to invitations, not
acceptance, assistance need, unique people, or staff time. A smaller budget
would require a different operating rule developed and evaluated separately;
this illustration does not choose that rule from the holdout.

\paragraph{Uncertainty and group heterogeneity in the stipulated loss}
The preceding score ordering is exact for the retained finite-cohort errors.
To distinguish it from an expected-loss ranking under repeated sampling,
an exploratory sensitivity holds $c_{\mathrm{FP}}=1$, $c_R=0$, and examines
only the two previously stated values $c_{\mathrm{FN}}\in\{2,3\}$.
For each record, we subtract the logistic loss from the CatBoost loss and
bootstrap that paired difference. The calculation uses 5,000 ordinary-row
resamples with seed 20261212, the same draws for both scenarios, and
2.5\%/97.5\% percentile endpoints. It is reproduced equivalently from the
eight joint outcome/prediction cell counts using multinomial resampling;
this calculation therefore requires no individual prediction records.

\begin{table}[ht]
\centering
\footnotesize
\setlength{\tabcolsep}{4pt}
\caption{Exploratory paired hypothetical-loss contrasts, CatBoost minus
logistic regression, at $c_{\mathrm{FP}}=1$ and $c_R=0$. Means are per record
in stipulated unitless loss units. Intervals are nominal pointwise 95\%
percentile summaries, conditional on the fitted models and costs; they are
not multiplicity-adjusted or estimates of service effects.}
\label{tab:paired-hypothetical-loss}
\begin{tabular}{rrr}
\toprule
$c_{\mathrm{FN}}$ & Mean difference & Nominal interval \\
\midrule
2 & $+0.00324$ & $[-0.01521,\,0.02103]$ \\
3 & $-0.00291$ & $[-0.02879,\,0.02232]$ \\
\bottomrule
\end{tabular}
\end{table}

The paired standard errors are 0.00911 and 0.01281, respectively; 327 records
receive different binary classifications from the two models. Both intervals
include zero. Thus the exact point-score reversal is not evidence of an
established population loss ordering. This interpretation assumes independent,
exchangeable records, which the supplied data cannot authenticate. It omits
training variability, retrospective selection, and uncertainty about whether
the stipulated penalties or action mapping are appropriate.

The aggregate contrast also conceals group variation. At ratio three, the
CatBoost-minus-logistic total score differences for the four known-age groups
in ascending age order are $-19$, $-5$, $+19$, and $-7$; Missing contributes
$+3$, summing to $-9$. At ratio two they are $-12$, $+1$, $+22$, $-3$, and
$+2$, summing to $+10$. The retained computational materials document every group, its denominator,
and its per-record contrast. These descriptive allocations use common
hypothetical penalties; they do not estimate actual group burdens, identify
who is least advantaged, or establish a preferable assistance policy.

The ethical conflict remains among feasible alternatives even if the cost ratio of three is accepted, $c_R=0$, and $B\geq575$. That error-only criterion favors CatBoost, whereas a reviewer prioritizing a smaller known-age equalized-odds gap may favor logistic regression. Yet CatBoost has higher TPR \emph{and} FPR point estimates in each of the four known-age intervals. For example, in $(0,25]$, logistic regression identifies $12/23$ positive labels and flags $2/13$ negative labels, compared with $19/23$ and $4/13$ for CatBoost. Under the stipulated invitation policy, more recorded claimants receive invitations, alongside more invitations to records without a recorded claim; neither count establishes assistance need, benefit, or burden. The smaller gap does not by itself establish that a group receives more beneficial assistance. These are primary-split point comparisons, with the small-denominator, missing-age, and candidate-ID sensitivities described later; they do not establish population dominance or an actual service effect.

A Kantian review can require truthful communication, a usable refusal option, and continued ordinary service regardless of participation~\cite{kant2012groundwork}. Here these are explicitly adopted constraints on both alternatives; a lower illustrative loss cannot compensate for violating them. Consequentialist reviewers must defend the cost ratio and examine omitted effects across affected parties, rather than select weights that favor a preferred model~\cite{mill1863utilitarianism}. A Rawlsian review asks who faces disadvantage and barriers to assistance; it cannot infer that identity from an age interval or from the largest error gap~\cite{rawls1999justice,binns_fairness_ml}. A smaller aggregate penalty and a smaller parity gap can therefore support different provisional choices without either settling the ethical judgment.

Alternatives include targeted invitations with an accessible self-referral route, assistance available only on request, and a capacity-matched comparison using operating rules selected on development data. Their accessibility, burden, and effectiveness are not estimated here. 

Table~\ref{tab:decision_record} records this example
using the proposed fields. The retained \texttt{decision\_record.json} maps evidence identifiers
to the aggregate files and distinguishes hypothetical
assumptions from observations. The owners and positions are proposed roles, not accounts
of participants in an implemented institutional review.

\begin{table*}[ht]
\centering\small
\caption{Populated decision record for the hypothetical invitation case.
The record documents conditional reasoning; it does not authorize deployment
or establish the benefit of a service policy.}
\label{tab:decision_record}
\setlength{\tabcolsep}{4pt}
\renewcommand{\arraystretch}{1.08}
\begin{tabularx}{\textwidth}{@{}p{0.16\textwidth}>{\raggedright\arraybackslash}X@{}}
\toprule
Field & Entry for the worked case \\
\midrule
Decision and objective & R1: compare optional invitations under declared
error and resource penalties, subject to stated constraints. The target
remains a recorded claim label, not assistance need. \\
Action and alternatives & One invitation per positive classification in
the illustration; retain ordinary service. Compare targeted invitations,
self-referral, and on-request assistance without attributing unmeasured
outcomes to them. \\
Constraints & Permission, population, horizon, and prospective-feature
prerequisites are assumed for R1. Truthful communication, refusal, continued
service, and the invitation budget are explicit conditions. The actual-data
review R0 remains deferred. \\
Empirical premises & E1: shared-holdout counts and model version; E2:
known-age counts and intervals; E3: candidate-ID split sensitivity; E4:
public content match and unresolved collection and permission conditions; E5:
simultaneous-gap bounds, paired hypothetical-loss uncertainty, and group
score decomposition. \\
Normative assumptions & Nonnegative, non-overlapping penalties in the
displayed loss; a separately justified group-harm interpretation; stated
authority for constraints. None is inferred from AUC or the claim label. \\
Accountable roles & Model-risk owner records the outcome; operational
owner defines actions and capacity; data steward reviews E4; independent
validation checks E1--E3 and E5; affected-user and appeals representatives can
contest burdens and their valuation. \\
Dissent and alternatives & A preference for lower aggregate error loss can
conflict with a preference for a smaller known-age gap. Neither identifies
the least advantaged or settles the value of assistance. Record unresolved
priority judgments rather than average them into an unexplained score. \\
Reopening conditions & Reconsider when the accepted loss ordering changes,
capacity excludes an option, a constraint fails, the population or model
version changes, or authenticated evidence or reported burdens change the
premises. No operational outcome has been observed here. \\
\bottomrule
\end{tabularx}
\end{table*}

The example demonstrates a checkable property of the record: changing an
accepted cost assumption can reverse the conditional comparison while E1
stays fixed, whereas E3 changes the evidential strength of the disparity
argument. Recording the two routes separately makes the stated reason for
reconsideration inspectable. Whether this improves actual decisions remains
an implementation question.

If the hypothetical institution accepts $c_{\mathrm{FP}}=1$, $c_{\mathrm{FN}}=3$, $0\leq c_R<9/67$, and $B\geq575$, and finds the additional contact burden acceptable under its constraints, CatBoost has the lower point score \emph{for that stated criterion}; accepting the ratio of two reverses that point-score ordering. This is not a demonstrated population-level loss advantage. A justified overall decision must also address distribution and alternatives. Where those judgments remain contested, a reversible, consent-respecting comparison of service policies can be proposed instead of declaring either model ethically superior. Such a study would measure participation, burden, access, and outcomes separately from prediction accuracy. This case demonstrates how the review makes disagreement inspectable; no contact policy, welfare improvement, or governance intervention has been tested in the present study.

\subsection{Monitoring \& Fairness Auditing}

Monitoring should disaggregate evaluation by authorized, decision-relevant groups, reporting denominators, prevalence, error rates, and uncertainty. Candidate dimensions include age, gender, marital status, income, and urbanicity, subject to the actual use and data conditions. The present audit evaluates age and does not establish intersectional effects. Unexpected behavior involving \texttt{INCOME}, \texttt{URBANICITY}, or \texttt{OCCUPATION} should prompt investigation of possible pathways; an important feature is not thereby a verified proxy or a discriminatory mechanism.

\begin{figure}[ht]
\centering
\includegraphics[width=\linewidth]{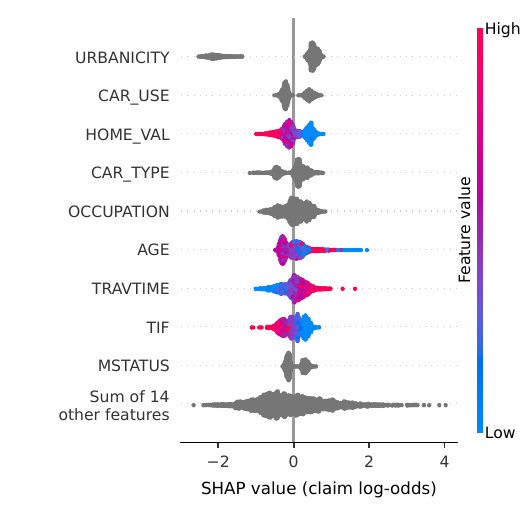}
\caption{Native CatBoost SHAP summary on all 3,091 audited holdout records. Horizontal position is a contribution to log-odds. Nine features are ordered by mean absolute contribution; the final row sums the remaining 14 signed contributions for each record. The pink/blue scale encodes high/low numeric inputs within each feature; categorical and aggregate rows are gray. Contributions describe the fitted model rather than causal effects.}
\label{fig:shap-summary}
\end{figure}

The monitoring owner should define changes that trigger investigation, such as a distribution shift, an unexplained error pattern, or a substantiated complaint. A response must connect the finding to the affected decision and then be evaluated separately. Neither retraining nor enforcing a selected parity measure guarantees improved policyholder outcomes. Figure~\ref{fig:shap-summary} provides descriptive model evidence for that review.

\subsection{Communication \& Disclosure}

Documentation should summarize model behavior, influential factors, intended use, ethical controls, and principal limitations. Internal reviewers need sufficient detail to examine the evidence; customer-facing information should explain the role of automation, the reason for the actual action, and routes to correction or review. Technical attribution plots and communication for an affected individual serve different purposes. Information should be accessible, and its comprehension and usefulness should be evaluated~\cite{mitchell2019modelcards,tabassi2023airmf}. Any jurisdiction-specific disclosure duties require separate assessment.

The communication owner should distinguish measured findings, reasoned recommendations, and proposed extensions. In this case, statements about age errors and recorded amounts are measurable results; claims about improved trust, effective recourse, or welfare are not outcomes that the study has observed.

\subsection{Governance \& Infrastructure}

A model-risk committee or designated accountable function should record its review of new models and material changes. Quarterly fairness and performance reports may be an illustrative starting point for a stable use, with additional review after significant data changes, updates, unusual errors, or substantiated complaints. Frequency should be justified by risk and observed change rather than treated as an empirically established schedule. The documentation bundle should contain version history, executable code, data and permission review, validation records, subgroup assessments, explanatory analyses, decision reasons, and responsible owners.

Appeals and overrides should be integrated into the relevant operational workflow, with authority to correct individual decisions and investigate recurring failures. The governance owner should evaluate delays, accessibility, override quality, and downstream outcomes before claiming that these arrangements work. Structured comparison, explanation, monitoring, and documented oversight provide a process for assessing the conditions for responsible deployment. Their presence alone does not establish successful implementation or justified trust.

\section{Results \& Discussion}
\label{sec:results-discussion}

This section evaluates classification of recorded claim occurrence and regression of recorded amount. The primary evaluation compares fixed Random Forest, CatBoost, MLP, Gradient Boosting, logistic-regression, and constant-baseline specifications. Supplemental diagnostics address uncertainty in disparity comparisons, threshold sensitivity, repeated partitions, a Gamma amount model, tail errors, and the candidate identifier recovered during source verification. These analyses address the evidence questions in the Introduction while keeping the proposed ethical standards distinct from measured outcomes.

\subsection{Data and Reproducible Evaluation}

\paragraph{Dataset and preparation}
The author reports receiving \texttt{car\_insurance\_claim.csv} through the CMU 46-898 course handout. This describes the acquisition route; the underlying handout has not been independently inspected. The supplied file contains 10,302 records, two targets, and 23 predictors, with 2,746 positive \texttt{CLAIM\_FLAG} labels. Every positive-label record has positive \texttt{CLM\_AMT}, and every negative-label record has zero amount; neither target is missing. In this paper, ``claimant'' is shorthand for a record with that positive label, without an independently verified person or prediction horizon.

Source verification identifies a public content match: version 1 of \emph{Car Insurance Claim Data}, distributed by Kaggle account \texttt{xiaomengsun} and released on October 15, 2018~\cite{xiaomengsun2018_car_insurance}. Its CSV has 10,302 rows and 27 columns. Selecting the 25 supplied columns and normalizing dollar signs, grouping commas, and decimal representation in the five monetary columns yields an exact match of all 257,550 shared cells in the same row order. The public copy additionally contains \texttt{ID} and \texttt{BIRTH}; these fields are excluded from all prediction feature sets. The comparison script, raw-file fingerprints, normalized fingerprints, and retrieved metadata are documented in the retained computational materials. Content identity establishes a traceable public distribution, not the original collector or a documented chain of authorization.

The Kaggle metadata lists its license as \texttt{Unknown}. The original collection setting, population, real-versus-synthetic status, currency, outcome window, and applicable reuse permissions remain unverified. Monetary formatting does not establish a particular dollar currency. The supplied dictionary specifies five-year histories for \texttt{OLDCLAIM} and \texttt{CLM\_FREQ}; these do not establish a future outcome period or prospective feature availability. Accordingly, the empirical task is classification and estimation of recorded outcomes, not a validated forecast of future claims.

One exact duplicate in the supplied 25-column table is removed, retaining its first occurrence and leaving 10,301 records. One negative \texttt{CAR\_AGE} value is treated as missing. After these rules, missing counts are 7 for \texttt{AGE}, 548 for \texttt{YOJ}, 570 for \texttt{INCOME}, 575 for \texttt{HOME\_VAL}, 665 for \texttt{OCCUPATION}, and 640 for \texttt{CAR\_AGE}. Both targets are excluded from the 23-predictor feature set. Retained source-row indices and a source fingerprint identify the exact analyzed input. The supplied table has no identifier; the later-matched public \texttt{ID} is assessed separately as a candidate grouping field because its entity meaning is unverified.

\paragraph{Shared partition and preprocessing}
An unstratified random 70/30 split with seed 42 assigns 7,210 records to training and 3,091 to evaluation. These contain 1,946 and 800 claimants, respectively. Amount models train only on the claimants inside the same outer training partition. This common split also supports evaluation of an occurrence-probability times conditional-amount estimate on all held-out records.

Numeric imputation medians are fitted on the relevant training partition. Categorical missing values become \texttt{Unknown}. Scikit-learn models use training-fitted one-hot encoding with unseen categories ignored; logistic regression and MLP additionally standardize numeric predictors. CatBoost uses native categorical values and training-fitted numeric medians. Amount preprocessing is fitted on training claimants only. MLP amount targets are standardized inside training. The MLP early-stopping subset comes from already transformed outer-training data; predictor transformations and, for amount prediction, target standardization therefore see observations subsequently assigned to inner validation. The early-stopping score is not a strictly preprocessing-isolated validation estimate. The outer holdout is not used by any fitted transformation. A strict inner-validation design would split before fitting both predictor and target transformations; this bounded limitation is retained rather than presenting the current internal score as independently validated performance.

The implementation audit identifies three reproducibility failures in the supplied source notebook: five full-data imputation medians, separate occurrence and claimant-only partitions, and inconsistent model identities in explanation and subgroup cells. The present pipeline uses training-fitted transformations, a common outer split, and model-specific saved prediction columns. The source artifact and executed audit implementation are fingerprinted in the retained research manifest. Demonstration scripts with random labels or hardcoded results supply no empirical evidence. Because multiple implementation choices changed together, the study does not isolate a causal performance effect of any one correction.

\paragraph{Fixed models and evaluation}
Classification compares a training-prevalence predictor, logistic regression, Random Forest, CatBoost, and MLP. Conditional-amount prediction compares training-mean and training-median constants, Gradient Boosting, CatBoost, and MLP. Table~\ref{tab:settings} records principal settings; effective parameters and versions are documented in the retained code~\cite{scikit-learn,prokhorenkova2018catboost}. The primary specifications were fixed before generating their predictions, without a hyperparameter search or holdout-driven threshold selection. This was a retrospective reconstruction, not an externally preregistered study. Supplemental specifications were declared before the additional fits but after inspection of the primary results, and are therefore exploratory. Recorded versions are Python 3.12.16, NumPy 2.3.5, pandas 2.2.3, scikit-learn 1.8.0, and CatBoost 1.2.8; the retained research materials document the complete pinned environment.

\begin{table*}[ht]
\caption{Fixed specifications for the primary evaluation. All supported estimator seeds are 42.}
\label{tab:settings}
\centering\small
\begin{tabularx}{\textwidth}{@{}p{0.20\textwidth}>{\raggedright\arraybackslash}X@{}}
\toprule
Estimator & Principal specification \\
\midrule
Logistic regression & L2 regularization, $C=1$, L-BFGS, maximum 2,000 iterations; standardized numeric inputs and one-hot categories \\
Random Forest classifier & 100 trees, unrestricted depth, square-root feature sampling; one-hot categories \\
Gradient Boosting regressor & 100 trees, depth 3, learning rate 0.1, squared-error loss; one-hot categories \\
CatBoost classifier/regressor & 1,000 trees, depth 6, learning rate 0.05, CPU, two threads; Logloss/RMSE objective and native categories \\
MLP classifier/regressor & Hidden layers $(64,32)$, ReLU, Adam, initial learning rate 0.001, maximum 500 epochs, 10\% internal validation, patience 20; amount targets standardized within training \\
\bottomrule
\end{tabularx}
\end{table*}

Classification uses threshold 0.5. MLP fitting stops after 52 classification epochs and 69 amount epochs; no convergence warnings were captured. Negative amount predictions are clipped to zero before evaluation, affecting 11 MLP predictions and none of the other amount models on held-out claimants. Classification metrics include ROC AUC, average precision (AP), Brier score, log loss, precision, recall, F1, and confusion counts. AP is average precision, not trapezoidal precision--recall area. Amount metrics include RMSE, MAE, and signed mean error, defined as prediction minus observation.

\paragraph{Uncertainty and scope}
For the primary performance summaries and contrasts, 2,000 paired bootstrap resamples use the same held-out rows across models, seed 20261211, and 2.5\%/97.5\% percentile endpoints~\cite{efron1979bootstrap}. Group rates use Wilson 95\% intervals with the appropriate denominators~\cite{wilson1927inference}. These intervals condition on the fitted models, assume independent rows, and omit training variability and deployment shift. They are not simultaneous across comparisons. This dataset and earlier results have already informed the project; the reconstructed holdout is retrospective, not an independent external cohort.

\subsection{Binary Classification: Recorded Claim Occurrence}

Table~\ref{tab:classification} reports the primary classification results. CatBoost achieves ROC AUC 0.8116, compared with 0.8104 for logistic regression, 0.8022 for Random Forest, and 0.8013 for MLP. The paired CatBoost-minus-logistic AUC difference is 0.0012, with a 95\% interval of $[-0.0086,0.0111]$. This does not establish superiority or equivalence. Logistic regression has the lowest Brier score, 0.1434, and log loss, 0.4477, among the evaluated models.

\begin{table*}[ht]
\caption{Primary retrospective recorded-occurrence results. Threshold 0.5; AUC intervals are paired-bootstrap 95\% intervals conditional on the fitted models. AP denotes average precision.}
\label{tab:classification}
\centering\small
\begin{tabular}{@{}lcccccc@{}}
\toprule
Model & ROC AUC [95\% CI] & AP & Brier & Precision & Recall & F1 \\
\midrule
Prevalence baseline & 0.500 [0.500, 0.500] & 0.259 & 0.192 & --- & 0.000 & 0.000 \\
Logistic regression & 0.810 [0.793, 0.828] & 0.610 & 0.143 & 0.683 & 0.434 & 0.531 \\
Random Forest & 0.802 [0.784, 0.819] & 0.596 & 0.148 & 0.662 & 0.386 & 0.488 \\
CatBoost & 0.812 [0.794, 0.828] & 0.623 & 0.144 & 0.637 & 0.458 & 0.532 \\
MLP & 0.801 [0.783, 0.818] & 0.602 & 0.148 & 0.648 & 0.415 & 0.506 \\
\bottomrule
\end{tabular}
\end{table*}

\begin{figure}[ht]
\centering
\includegraphics[width=\columnwidth]{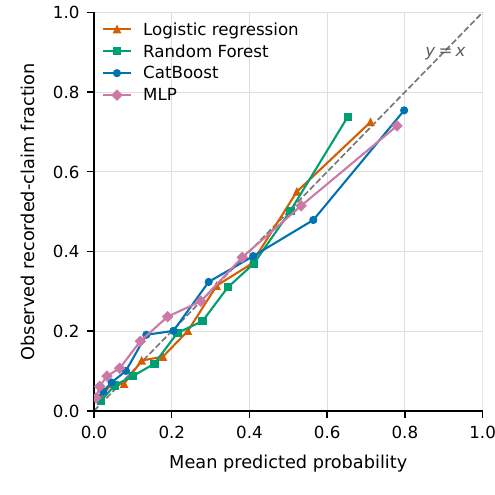}
\caption{Holdout reliability curves using ten quantile-based probability bins; ties may prevent equal bin counts. The curves are descriptive and do not certify calibration or provide simultaneous uncertainty bands.}
\label{fig:calibration}
\end{figure}

CatBoost achieves recall 0.4575 and AP 0.6227. At threshold 0.5, it has 366 true positives, 209 false positives, 434 false negatives, and 2,082 true negatives. Logistic regression has 347 true positives, 161 false positives, 453 false negatives, and 2,130 true negatives, with recall 0.4338. AUC measures ranking, whereas probability-error scores and threshold-specific rates address different aspects of performance. Figure~\ref{fig:calibration} supplements these metrics with descriptive reliability curves.

From an ethical perspective, false negatives can matter if underestimating risk leads to inadequate reserves, poor service planning, or another specified institutional consequence. A false negative in \texttt{CLAIM\_FLAG} prediction means that a record with a positive claim label was classified negative. It does not mean a valid claim was denied. The observed labels therefore cannot establish claim-approval inequity or identify which prediction is favorable to the policyholder without a downstream decision rule.

\subsection{Regression: Recorded Claim Amount}

Table~\ref{tab:regression} evaluates conditional amounts on the 800 held-out claimants. The training-mean baseline has the lowest RMSE, 7,635.53; the training-median baseline has the lowest MAE, 2,964.36. CatBoost RMSE is 7,955.41, Gradient Boosting RMSE is 7,983.04, and MLP RMSE is 8,313.55. The tested MLP specification therefore has no demonstrated advantage over these primary comparators. The amount-error intervals are wide, and the fixed specifications on one split do not establish the best achievable performance of any model family.

\begin{table*}[ht]
\caption{Primary conditional recorded-amount results on positive-label records from the shared holdout. Errors are in the supplied amount units. Bias is mean predicted minus observed amount; intervals are conditional paired-bootstrap 95\% intervals.}
\label{tab:regression}
\centering\small
\begin{tabular}{@{}lccc@{}}
\toprule
Model & RMSE [95\% CI] & MAE [95\% CI] & Bias \\
\midrule
Mean baseline & 7635.53 [5650.74, 9694.71] & 3421.12 [2990.60, 3886.44] & 270.96 \\
Median baseline & 7749.51 [5675.77, 9845.36] & 2964.36 [2509.66, 3456.23] & -1351.70 \\
Gradient Boosting & 7983.04 [6071.82, 9970.74] & 3685.00 [3244.04, 4162.18] & 243.84 \\
CatBoost & 7955.41 [6076.19, 9929.35] & 3798.85 [3353.40, 4273.10] & 368.46 \\
MLP & 8313.55 [6585.01, 10220.68] & 4543.47 [4116.90, 5031.98] & 739.96 \\
\bottomrule
\end{tabular}
\end{table*}

\paragraph{Occurrence and amount in an all-record target}
Let $C$ indicate a claim, $Y$ be the recorded amount, and $X$ be the predictor vector. Define $p(x)=\Pr(C=1\mid X=x)$ and $\mu_c(x)=\mathbb{E}[Y\mid C=c,X=x]$. Total expectation gives
\begin{equation}
\begin{split}
\mathbb{E}[Y\mid X=x]
&=p(x)\mu_1(x)\\
&\quad+[1-p(x)]\mu_0(x).
\end{split}
\label{eq:expected-loss}
\end{equation}
Because the supplied target is zero for nonclaimants, its implied expected amount reduces to $p(x)\mu_1(x)$. This is an occurrence--amount identity, not a claim-count frequency model, and requires no independence assumption between occurrence and amount. Interpreting it as annual loss, a premium, or a reserve requires exposure definitions and institutional information absent here.

\begin{table}[ht]
\caption{Exploratory all-record amount comparisons on the aligned holdout. Constant baselines are fitted on training data.}
\label{tab:allpolicy}
\centering\footnotesize
\begin{tabular}{@{}lrr@{}}
\toprule
Predictor & RMSE & MAE \\
\midrule
All-record training mean & 4565.54 & 2194.82 \\
All-record training median (zero) & 4778.72 & 1417.72 \\
Logistic $\times$ claimant mean & 4399.31 & 1779.41 \\
CatBoost $\times$ claimant mean & 4393.92 & 1724.76 \\
CatBoost $\times$ CatBoost amount & 4471.04 & 1784.23 \\
\bottomrule
\end{tabular}
\end{table}

Table~\ref{tab:allpolicy} evaluates the product directly on the aligned holdout. CatBoost probability times the training-claimant mean has RMSE 4,393.92, compared with 4,471.04 for CatBoost probability times learned CatBoost amount. The latter's RMSE increase is 77.12, with a paired 95\% interval of $[45.67,123.56]$. These exploratory component comparisons do not establish an added benefit from learned severity. The all-record zero predictor has the lowest observed MAE among the evaluated predictors, consistent with the many zero outcomes, but underestimates expected loss. Squared-error and absolute-error objectives target different quantities: conditional means and conditional medians, respectively.

\subsection{SHAP Interpretation and Ethical Auditing}

The global and summary plots in Figures~\ref{fig:top-features} and~\ref{fig:shap-summary} use native CatBoost SHAP values on all 3,091 held-out records, with contributions on the raw log-odds scale and no separately supplied background dataset. The beeswarm uses the standard SHAP 0.50.0 red/blue palette, with categorical inputs and the signed aggregate of the remaining 14 features shown in gray; its vertical offsets aid visibility and have no statistical meaning. Numeric colors encode inputs after training-fitted imputation, not outcomes. The largest mean absolute contributions are from \texttt{URBANICITY}, \texttt{CAR\_USE}, \texttt{HOME\_VAL}, \texttt{CAR\_TYPE}, and \texttt{OCCUPATION}. A targeted refit used to regenerate the summary plot matches saved occurrence probabilities to within $1.12\times10^{-16}$; the maximum SHAP additivity residual is $2.22\times10^{-14}$.

An additive explanation represents a specified model output as $f(x)=\phi_0+\sum_j\phi_j(x)$~\cite{lundberg2017shap}. Its interpretation depends on feature-distribution assumptions and the distinction between observational and interventional quantities~\cite{janzing2020causal}. Socially salient inputs warrant examination, but a large attribution does not establish a protected-attribute correlation, causal discrimination, or a feasible way to change the outcome. In particular, a hypothetical change to age, occupation, or income is not automatically actionable recourse~\cite{ustun2019recourse}.

\begin{figure*}[ht]
\centering
\includegraphics[width=0.97\textwidth]{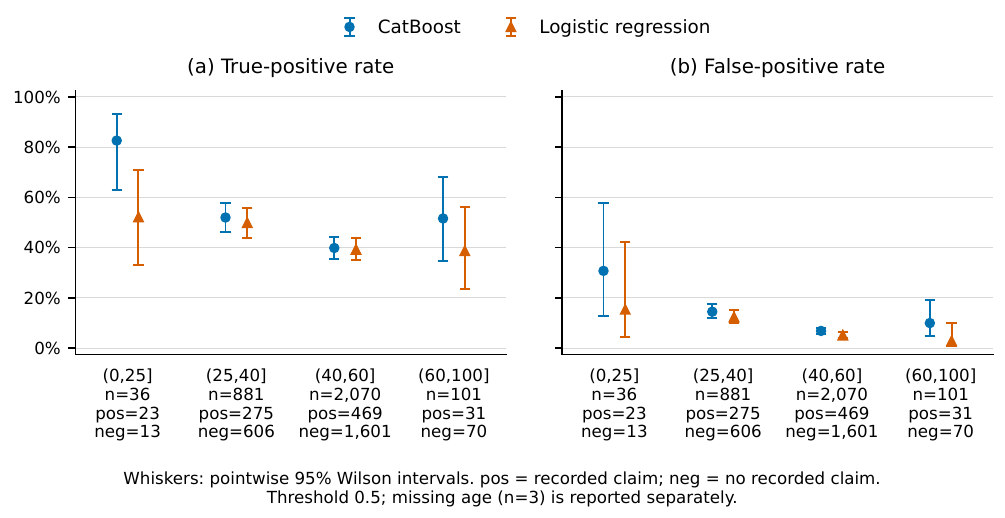}
\caption{Primary age-group true-positive and false-positive rates for CatBoost and logistic regression, with pointwise Wilson 95\% intervals. The $(0,25]$ and $(60,100]$ groups have much smaller denominators than $(40,60]$. The three missing-age records are reported separately in Appendix~\ref{sec:appendix-fairness}.}
\label{fig:fairness-dashboard}
\end{figure*}

To investigate age-based differences, the audit retains the source notebook's age boundaries and reports group sizes, prevalence, and uncertainty in Appendix~\ref{sec:appendix-fairness}. CatBoost's $(0,25]$ group has TPR $19/23=82.6\%$, compared with $187/469=39.9\%$ in $(40,60]$. These are observed prediction differences, not differences in approval or favorable treatment. Figure~\ref{fig:fairness-dashboard} compares CatBoost and logistic regression on the same records.

These findings inform the proposed recommendations for disaggregated auditing, local explanation where useful, and documentation of deployment boundaries, overrides, and recourse. They also qualify those recommendations: parity alone can be uninformative, explanations do not demonstrate actionability, and no intervention has been shown here to improve actual policyholder outcomes.

\subsection{Supplemental Diagnostics and Sensitivity Analyses}
\label{sec:supplement-results}

The following analyses were specified after inspection of the primary results.
They test particular sensitivities and introduce a comparator; they do not
constitute an independent confirmation study. Saved protocols record thresholds,
seeds, model settings, and resampling rules. No result is used to select a
deployment model or threshold.

\paragraph{Uncertainty in the age-gap contrast}
For CatBoost and logistic regression, the known-age domain is the four intervals
explicitly stated in Equation~\eqref{eq:equalized-odds-gap}. A paired bootstrap
resamples rows within each age-by-recorded-outcome stratum, preserving its observed
denominator and using the same sampled rows for both models. With 5,000
replicates and seed 20261211, the CatBoost-minus-logistic gap difference is
$0.2927$, with a percentile 95\% interval of $[0.0210,0.3849]$.
The individual gap intervals are $[0.2876,0.5905]$ for CatBoost and
$[0.1110,0.4278]$ for logistic regression. These nominal intervals condition
on the fitted models and observed stratum sizes, assume exchangeable independent
rows within strata, and are not adjusted for multiple comparisons. The
maximum-gap statistic is sensitive to small groups and can change which group
determines the maximum. At population ties, maxima and minima can be nondifferentiable, so validity of an ordinary bootstrap for these functionals requires additional conditions~\cite{fang2019inference}. No coverage study or verification of those conditions is supplied here. This qualification does not demonstrate that the reported intervals are invalid; it limits them to nominal, conditional uncertainty summaries. This result does not resolve the unverified entity dependence or justify an ethical model ranking. The missing-age sensitivity is reported separately in
Table~\ref{tab:domain-sensitivity}.

\paragraph{Conservative simultaneous sensitivity}
A second exploratory sensitivity calculation uses a protocol frozen after
inspection of the earlier results and before these additional calculations.
It avoids relying on differentiability of the maximum-gap statistic. For the two models, four
known-age groups, and two conditional error rates, we form 16 two-sided
Clopper--Pearson binomial intervals~\cite{clopper1934confidence}, each with
error probability $0.05/16$. A union bound gives at least 95\% simultaneous
coverage of the rate rectangle under the stated conditional-binomial sampling
model; independence among the 16 estimates is not required. Propagating this
rectangle through the range and maximum operations gives the bounds in
Table~\ref{tab:conservative-eo}. The appendix gives the construction and proof,
including the treatment of tied extremal rates.

\begin{table}[ht]
\centering
\footnotesize
\setlength{\tabcolsep}{4pt}
\caption{Conservative simultaneous bounds from the 16-rate
Clopper--Pearson/Bonferroni rectangle. The difference is CatBoost minus
logistic regression. Coverage is conditional on the assumed binomial sampling
laws; the observational unit and record independence remain unverified.}
\label{tab:conservative-eo}
\begin{tabular}{lrr}
\toprule
Quantity & Estimate & Simultaneous bounds \\
\midrule
Logistic known-age gap & 0.1346 & $[0.0178,\,0.6550]$ \\
CatBoost known-age gap & 0.4274 & $[0.0384,\,0.7237]$ \\
Gap difference & 0.2927 & $[-0.6166,\,0.7059]$ \\
\bottomrule
\end{tabular}
\end{table}

The conservative difference bounds include both signs. This does not refute
the earlier nominal bootstrap interval: the procedures use different coverage
constructions, and the simultaneous rectangle sacrifices precision. It does
show that the positive observed gap contrast alone does not settle a population
ordering under this conservative analysis. The finite-sample inclusion argument
holds at ties, but it does not establish that the required binomial laws describe
this retrospectively inspected file. The 16-rate adjustment does not provide
coverage for the entire retrospective model- or analysis-selection process.
Unknown dependence, training variability, and the effects of prior data
inspection remain unresolved.

\begin{figure*}[ht]
\centering
\includegraphics[width=0.97\textwidth]{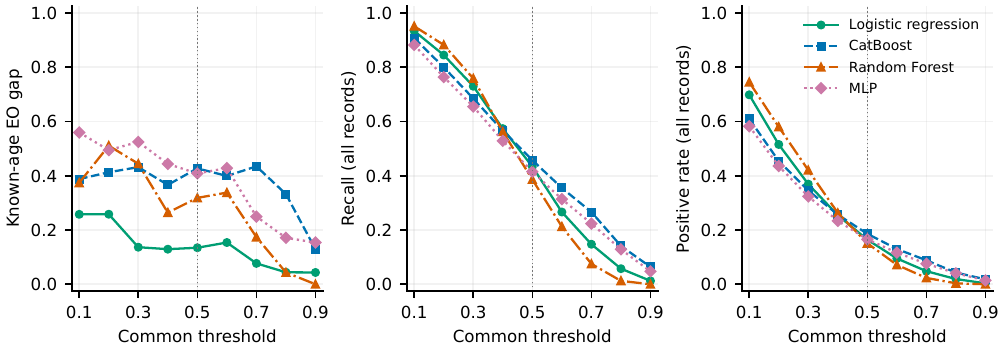}
\caption{Exploratory sensitivity to a common threshold on the primary holdout.
The left panel excludes missing age from the four-group gap; recall and
predicted-positive rate use all 3,091 held-out records. Points are fixed grid
evaluations, joined only for readability. The vertical line marks the primary
threshold 0.5. No threshold is selected from these data.}
\label{fig:threshold-sensitivity}
\end{figure*}

\paragraph{Operating-threshold sensitivity}
The fixed grid $\{0.1,0.2,\ldots,0.9\}$ is evaluated on the saved primary
probabilities, without fitting or choosing an optimal threshold.
Figure~\ref{fig:threshold-sensitivity} reports the known-age gap alongside
overall recall and predicted-positive rate. Logistic regression has a smaller
observed gap than CatBoost at all nine common thresholds, but common numerical
thresholds do not equalize recall, error costs, or decision consequences.
At threshold 0.9, their gaps are 0.0435 and 0.1291, while recalls fall to
0.0125 and 0.0638: only 10 and 51 of the 800 positive records are classified
positive. The prevalence predictor has gap zero at every grid point while
classifying either all records or no records positive. Shrinking a gap can
therefore accompany loss of useful detection. The retained computational materials document all group
confusion counts, FPRs, and denominators for each threshold; no mitigation or
policy benefit is inferred from these descriptive curves.

\paragraph{Repeated random partitions}
Five unstratified 70/30 splits use seeds 42, 104, 211, 307, and 419; estimator
seeds remain 42. Logistic regression and CatBoost occurrence models, the
CatBoost amount model, the Gamma model below, and relevant constants are
refitted with preprocessing fitted separately inside each training partition.
The seed-42 probability predictions reproduce the retained values within
$1.12\times10^{-16}$, and CatBoost amounts within $1.82\times10^{-12}$.
Table~\ref{tab:split-sensitivity} reports all five occurrence comparisons.
CatBoost AUC ranges from 0.8116 to 0.8239 and logistic AUC from 0.8067 to
0.8199. CatBoost has the larger known-age gap in each split, while the gap
difference ranges from 0.1618 to 0.2927. These overlapping retrospective
partitions are not independent replications, so ranges and individual values
are reported without treating five scores as an independent-sample confidence
interval. They vary partition composition, not every source of model
uncertainty or population shift.

\begin{table*}[ht]
\centering\small
\caption{Exploratory partition sensitivity at threshold 0.5. Each random split
has 3,091 test rows. The candidate-ID split has 3,082 test rows and no shared
candidate IDs; its unverified grouping semantics make it a separate stress
test. EO denotes the known-age equalized-odds gap in
Equation~\eqref{eq:equalized-odds-gap}.}
\label{tab:split-sensitivity}
\begin{tabular}{@{}lrrrrrr@{}}
\toprule
Partition & Positives & Logistic AUC & CatBoost AUC & Logistic EO & CatBoost EO & EO difference \\
\midrule
Random, seed 42  & 800 & 0.8104 & 0.8116 & 0.1346 & 0.4274 & 0.2927 \\
Random, seed 104 & 814 & 0.8104 & 0.8192 & 0.2121 & 0.4408 & 0.2287 \\
Random, seed 211 & 826 & 0.8199 & 0.8239 & 0.3000 & 0.5333 & 0.2333 \\
Random, seed 307 & 833 & 0.8125 & 0.8225 & 0.2561 & 0.4223 & 0.1663 \\
Random, seed 419 & 824 & 0.8067 & 0.8224 & 0.3649 & 0.5267 & 0.1618 \\
Candidate ID, seed 42 & 801 & 0.8054 & 0.8096 & 0.5007 & 0.5208 & 0.0201 \\
\bottomrule
\end{tabular}
\end{table*}

\paragraph{Candidate-identifier sensitivity}
The content-matched public file permits a further check of grouping that the
supplied 25-column file cannot support on its own. Before deduplication, its
10,302 rows contain 8,753 distinct \texttt{ID} values and 1,549 excess
occurrences beyond one per ID. After applying the primary duplicate rule,
1,332 repeated-ID groups contain 2,880 of the 10,301 retained records,
with 1,548 excess occurrences. These counts describe repeated values,
not verified repeated people or policies. Among the repeated-ID groups, 829
have more than one nonmissing \texttt{AGE}, 829 have more than one nonmissing
\texttt{BIRTH}, and 35 have more than one nonmissing \texttt{GENDER}.
Every repeated-ID group varies on at least one supplied predictor. The
record timing and entity meaning are undocumented.

The primary random split shares 615 candidate IDs between training and test:
658 of 3,091 test records (21.29\%) have an ID also present in training.
This raises a dependence question but does not, without authenticated semantics,
prove person-level leakage. As an exploratory stress test, one
\texttt{GroupShuffleSplit} with seed 42 reserves 30\% of distinct IDs,
giving 7,219 training rows and 3,082 test rows, including 801 positives.
The partitions contain 6,127 and 2,626 distinct IDs with no overlap.
The same predictors and fixed occurrence-model settings are used; neither
\texttt{ID} nor \texttt{BIRTH} enters the predictor set.

On this holdout, logistic and CatBoost AUCs are 0.8054 and 0.8096,
Brier scores are 0.1474 and 0.1484, and recalls are 0.4207 and 0.4769.
Their known-age gaps are 0.5007 and 0.5208, narrowing the CatBoost-minus-logistic
difference from 0.2927 to 0.0201. The smallest age interval contains 33
records, with only 18 positives and 15 negatives: its TPRs are $15/18$
and $16/18$, and FPRs are $2/15$ and $8/15$, respectively.
The retained computational materials document counts and pointwise intervals for every group.
Because partition composition changes together with grouping, this comparison
does not estimate a causal leakage effect. It materially qualifies the
size of the primary disparity contrast and shows why a single row split
cannot establish robust group generalization.

\paragraph{Gamma mean comparator}
A log-link generalized linear model supplies a conventional positive-amount
comparator~\cite{nelder1972glm,scikit-learn}. Specifically, \texttt{GammaRegressor} uses
L2 weight 1.0 (penalty $\|\beta\|_2^2/2$ on the coefficients and an
unpenalized intercept), L-BFGS-B, tolerance $10^{-7}$, and at most 2,000 iterations.
Numeric medians and standardization, together with one-hot categorical
encoding, are fitted only on training claimants; no parameter search is
performed. It is a regularized Gamma-deviance mean estimator, not evidence
that the actual response distribution is Gamma. No supplemental fit emits
a convergence warning.

On the primary 800-claimant holdout, Gamma RMSE is 7,617.91 and MAE is
3,370.24 (Table~\ref{tab:gamma-contrasts}). Relative to the training-mean
baseline, the RMSE difference is $-17.61$ with a 95\% interval of
$[-59.40,26.08]$; the MAE difference is $-50.88$ with interval
$[-89.98,-10.93]$. Its RMSE is lower than the CatBoost amount model by
337.49, with interval $[-521.80,-219.08]$ for Gamma minus CatBoost.
The training-median baseline still has lower MAE, 2,964.36.
Consequently, the primary finding that simple constants outperform the
three initial learned amount models must not be generalized to all
learned models.

\begin{table*}[ht]
\centering\small
\caption{Exploratory Gamma comparisons. Difference is the named Gamma
predictor minus the comparator, so negative error differences favor Gamma.
Intervals use 5,000 paired ordinary-row bootstrap resamples, conditional
on fitted models and without multiplicity adjustment. Amount units are
those in the supplied data.}
\label{tab:gamma-contrasts}
\setlength{\tabcolsep}{4pt}
\begin{tabular}{@{}llrrl@{}}
\toprule
Target & Predictor & RMSE & MAE & RMSE difference [95\% CI] \\
\midrule
Positive-label records & Gamma & 7617.91 & 3370.24 & vs.\ mean: $-17.61$ [$-59.40$, $26.08$] \\
Positive-label records & Gamma & 7617.91 & 3370.24 & vs.\ CatBoost: $-337.49$ [$-521.80$, $-219.08$] \\
All records & CatBoost probability $\times$ Gamma & 4387.06 & 1715.07 & vs.\ probability $\times$ mean: $-6.85$ [$-17.68$, $4.42$] \\
\bottomrule
\end{tabular}
\end{table*}

Multiplying the fixed CatBoost occurrence probability by Gamma's conditional
mean gives all-record RMSE 4,387.06 and MAE 1,715.07.
Its RMSE difference from CatBoost probability times the claimant mean is
$-6.85$ with interval $[-17.68,4.42]$, and its MAE difference is
$-9.69$ with interval $[-17.38,-1.98]$.
The added model therefore supplies modest point improvements, with
uncertain RMSE improvement over the corresponding constant-amount
comparator. The new amount intervals use 5,000 paired ordinary-row
bootstrap resamples, seed 20261211, conditional on fixed models and
assuming exchangeable independent records. They do not account for
unverified within-ID dependence. Across the five random partitions,
Gamma conditional RMSE is lower than the mean baseline's in all five,
but conditional MAE is lower in three; the all-record product has lower
RMSE in four. These descriptive counts are not independent significance
tests. No additional partitions are selected or discarded.

\paragraph{Residual tails}
Among the 800 primary held-out positive amounts, the median is 4,058.50,
the empirical 99th percentile is 42,549.68, and the maximum is 107,586.
For each fitted predictor separately, the eight largest absolute errors
(1\% of records) contribute 63.74\% of total squared error for the mean
baseline, 64.07\% for Gamma, and 58.54\% for CatBoost.
The largest single error contributes 22.24\%, 21.99\%, and 20.29\%,
respectively. The tail records are retained in evaluation.
These diagnostics explain why RMSE can be sensitive to a few large errors
and why a small observed RMSE difference warrants caution. They do not
establish conditional heteroskedasticity, its cause, or group-specific
uncertainty. The proposed interval methods in the appendix remain
unevaluated; Gamma is a point predictor.

\subsection{Limitations and Evidential Boundaries}
\label{sec:limitations}

The findings are conditional on an inspected retrospective file and fixed
model specifications. Public content matching improves source traceability,
but the original collection process, population, real-versus-synthetic
status, permission chain, currency, feature timestamps, and outcome horizon
remain unverified. The candidate ID cannot yet authenticate entity-level
independence, and its stress test changes the magnitude of the disparity
contrast. Consequently, bootstrap and Wilson intervals are summaries
conditional on the stated sampling assumptions, not validated guarantees for
a target insurance population.

The reconstructed holdout, additional partitions, and later diagnostics all
use data already involved in the project. They neither erase the effect of
earlier inspection nor provide external validation. There is no nested
hyperparameter selection, broad search over model families, or fully
preprocessing-isolated MLP early-stopping assessment. Tail concentration and
small age denominators limit precision. The audit does not cover
intersectional groups, alternative authenticated populations, or longitudinal
outcomes. A statistically distinguishable contrast under one resampling
scheme does not by itself establish practical or ethical importance.

Recorded occurrence and amount are the only observed outcomes. Prices,
exposure periods, approvals, denials, appeal outcomes, stakeholder utilities,
and actual deployment actions are absent. No causal discrimination finding,
validated proxy relationship, prospective forecasting claim, welfare gain,
successful mitigation, or effective recourse intervention follows from the
reported metrics. The five standards are proposed normative guidance;
their feasibility and effects require stakeholder participation and
implementation research. Portfolio allocation, MPC, fairness penalties,
variance models, and prediction intervals provide explicitly bounded
extensions rather than completed empirical contributions.

\section{Conclusion}
\label{sec:conclusion}

This paper connects five ethical standards for insurance modeling with
Kantian, utilitarian, and Rawlsian reasoning, an explicit review procedure,
and a retrospective audit of recorded claim occurrence and amount.
The standards assign responsibilities for consent integrity, fairness
auditing, explanation, documentation, and human review. Their contribution
is a reasoned account of how evidence and unresolved obligations enter a
decision, with competing ethical arguments preserved for scrutiny.
The harder conflict case makes this contribution concrete: the observed CatBoost--logistic contrast combines 19 fewer false negatives with 48 more false positives. With positive false-positive cost and zero invitation cost, the hypothetical error-loss ordering changes at a cost ratio of $48/19$. Including a separate per-invitation cost adds the cost of 67 additional invitations to the contrast. A distinct invitation budget determines which fixed policies are feasible. The populated decision record separates these stipulated constraints and objectives from observed evidence, proposed responsibilities, dissent, and reopening conditions. Those calculations clarify the assumptions a review must defend; they do not measure welfare or establish an ethical ranking. Paired hypothetical-loss intervals at the two stated cost ratios both include zero, and the aggregate score differences conceal variation across age groups. Thus neither the finite-cohort score reversal nor the observed disparity contrast establishes a population or ethical ordering. No operational governance benefit is asserted without implementation evidence.

The empirical results support a qualified comparison. CatBoost and logistic
regression have similar primary AUCs, with no established superiority or
equivalence from their paired interval. Logistic regression has the smaller
observed known-age error-rate gap on the primary threshold grid and five
random partitions, but a candidate-ID split reduces the between-model gap
difference from 0.2927 to 0.0201. Missing age and small denominators further
demonstrate why the group domain and uncertainty must be explicit. The additional 16-rate simultaneous-binomial sensitivity yields a gap-difference bound of $[-0.6166,0.7059]$; its inclusion of both signs reinforces the conditional scope of the observed ordering. Its sampling assumptions remain unverified for this retrospective file.
The three primary learned amount models do not outperform simple constants
on their corresponding losses. A supplemental Gamma mean model improves
the observed RMSE slightly over the mean baseline, but its paired interval
includes zero; the amount tails dominate squared error. These findings
support comparative validation and careful interpretation of model
complexity, not a universal preference for one family.

The exact public content match and the author-reported CMU 46-898 course-handout
route improve the dataset's documentation. They leave the original
population, collection context, permissions, timing, and currency
unverified. Identifying those conditions, authenticating the observational
unit, specifying the intended institutional action, and obtaining
appropriate external evidence are prerequisites for a deployment
recommendation. The mathematical extensions clarify possible objectives,
constraints, and uncertainty procedures while retaining their untested
status. The resulting framework makes the basis and limits of each
recommendation inspectable, without treating predictive performance or
statistical parity as sufficient evidence of ethical acceptability.

\section{Appendix}
\label{sec:appendix}

The appendix separates mathematical foundations, proposed extensions, competing
ethical arguments, and measured age-group diagnostics. Table~\ref{tab:extension-map}
identifies the decision and additional evidence associated with each extension.
Equations~\eqref{eq:expected-loss} and~\eqref{eq:selection-decomposition} explain
the reported targets and group rates directly. The portfolio, MPC, fairness-penalty,
and interval formulations specify possible future analyses; their derivation does
not supply the missing observations or demonstrate an implemented intervention.

\begin{table*}[ht]
\caption{Role and evidence requirements of the conceptual extensions. None of the
proposed intervention or interval methods in this table is evaluated as a deployed policy.}
\label{tab:extension-map}
\centering\small
\begin{tabularx}{\textwidth}{@{}>{\raggedright\arraybackslash}p{0.17\textwidth}>{\raggedright\arraybackslash}p{0.23\textwidth}>{\raggedright\arraybackslash}X@{}}
\toprule
Extension & Possible institutional decision & Additional evidence and validation required \\
\midrule
Quadratic allocation and CER & Allocate resources or exposures under a declared benefit and adjustment-cost objective & Define allocation units, feasible actions, forecasts, costs, risk preference, and affected stakeholders; compare realized outcomes with an appropriate baseline. The claim labels do not supply returns or adjustment costs. \\
Receding-horizon allocation & Revise an allocation as state and forecasts change & Specify state dynamics, execution constraints and forecast updating; assess feasibility, sensitivity, and realized outcomes over time. No closed-loop performance or stability result is inferred here. \\
Fairness-penalized scoring & Select a predictor subject to a justified statistical constraint & Identify the decision and harm, justify the group definition and surrogate, tune using development data, then evaluate predictive and group outcomes on separate data. Convexity alone does not justify the ethical choice. \\
Adaptive prediction intervals & Communicate uncertainty or route uncertain amount estimates for review & Obtain a disjoint calibration sample; evaluate claimant coverage and width by group, including denominators and uncertainty. Verify the relevance of exchangeability and the downstream review action. \\
\bottomrule
\end{tabularx}
\end{table*}

\subsection{Mathematical Appendix}

\subsubsection{Optimality of One-Period Allocation with Quadratic Costs}

We consider portfolio weights $\pi_t\in\mathbb{R}^K$, forecasted
returns $\hat r_{t+1}\in\mathbb{R}^K$, and the previous allocation
$\pi_{t-1}$, while penalizing large allocation changes. Portfolio
choice provides the financial context for this formulation
\cite{brandt2009portfolio}; the quadratic cost is a specified
modeling approximation. Its possible insurance interpretation is
conceptual: the recorded-claims experiments do not estimate these
return forecasts, allocation costs, or portfolio outcomes.

\paragraph{Notation}
We define the following symbols used throughout this appendix:
\begin{itemize}
  \item $\pi_t$: allocation vector selected at time $t$;
  \item $\hat r_{t+1}$: returns forecast at time $t$ for the next period;
  \item $\Sigma_c=\Sigma_c^\top\succeq0$: quadratic adjustment-cost matrix;
  \item $\lambda>0$: weight on the adjustment-cost penalty;
  \item $\mathcal S$: feasible set under budget and nonnegativity constraints.
\end{itemize}
The cost matrix is not assumed to be a covariance matrix of returns.

\subsubsection{Objective Function}

The one-period objective is forecasted return net of the specified
quadratic adjustment cost. Define
\begin{equation}
\begin{split}
 f_t(\pi_t)
 &=\pi_t^\top\hat r_{t+1}\\
 &\quad-\lambda(\pi_t-\pi_{t-1})^\top
             \Sigma_c(\pi_t-\pi_{t-1}).
\end{split}
\label{eq:utility}
\end{equation}
We first examine $\max_{\pi_t\in\mathbb R^K}f_t(\pi_t)$; budget and
nonnegativity constraints are imposed below.

\paragraph{Proof of Concavity}
The gradient and Hessian are
\begin{align}
 \nabla f_t(\pi_t)
   &=\hat r_{t+1}-2\lambda\Sigma_c(\pi_t-\pi_{t-1}),\nonumber\\
 \nabla^2 f_t(\pi_t)&=-2\lambda\Sigma_c\preceq0.
 \label{eq:app-hessian}
\end{align}
Thus $f_t$ is concave when $\Sigma_c$ is positive semidefinite and
strictly concave when $\Sigma_c$ is positive definite. Maximizing
this concave objective over a convex set is a convex optimization
problem, equivalently minimizing $-f_t$\cite{boyd2004convex}.
Concavity alone does not establish that an unconstrained maximum
exists. If $\Sigma_c$ is singular and $\hat r_{t+1}$ has a nonzero
component in its null space, moving along a suitable unpenalized
direction makes the unconstrained objective unbounded above.

\paragraph{Unconstrained First-order Condition}
When $\Sigma_c\succ0$, the unique unconstrained maximizer satisfies
\begin{align}
 0&=\hat r_{t+1}-2\lambda\Sigma_c(\pi_t^{\mathrm{uc}}-\pi_{t-1}),
 \nonumber\\
 \pi_t^{\mathrm{uc}}
   &=\pi_{t-1}+\frac{1}{2\lambda}\Sigma_c^{-1}\hat r_{t+1}.
 \label{eq:app-unconstrained}
\end{align}
This adjustment responds to the forecast and is moderated by the
specified change penalty. It need not satisfy the portfolio budget
or nonnegativity constraints. If $\Sigma_c$ is singular but
$\hat r_{t+1}$ lies in its range, unconstrained maximizers instead
have the form
\begin{equation}
 \pi_t^{\mathrm{uc}}
 =\pi_{t-1}+\frac{1}{2\lambda}\Sigma_c^{+}\hat r_{t+1}+v,
 \qquad v\in\ker(\Sigma_c),
\end{equation}
where $\Sigma_c^{+}$ is the Moore--Penrose pseudoinverse.

\subsubsection{Convexity and Feasibility under Constraints}

The constrained problem is
\begin{align}
 \max_{\pi_t}\quad&f_t(\pi_t)\nonumber\\
 \text{subject to}\quad&\mathbf1^\top\pi_t=1,\qquad\pi_t\ge0.
 \label{eq:app-constrained}
\end{align}
It is a convex quadratic program in minimization form and can be
handled by standard quadratic-programming methods
\cite{boyd2004convex}. For $\Sigma_c\succ0$, completing the square
gives
\begin{equation}
\begin{split}
 f_t(\pi_t)
 &= f_t(\pi_t^{\mathrm{uc}})\\
 &\quad-\lambda(\pi_t-\pi_t^{\mathrm{uc}})^\top
             \Sigma_c(\pi_t-\pi_t^{\mathrm{uc}}).
\end{split}
\end{equation}
Consequently, the constrained solution is the weighted projection
\begin{equation}
 \pi_t^*=\mathop{\arg\min}_{\pi\in\mathcal S}
     (\pi-\pi_t^{\mathrm{uc}})^\top
       \Sigma_c(\pi-\pi_t^{\mathrm{uc}}).
 \label{eq:app-weighted-projection}
\end{equation}
Ordinary Euclidean projection is the special case in which
$\Sigma_c$ is a positive scalar multiple of the identity.

For completeness, the constrained first-order conditions can be
written with a budget multiplier $\nu$ and nonnegative multipliers
$s\in\mathbb R^K$:
\begin{align}
 2\lambda\Sigma_c(\pi_t^*-\pi_{t-1})
       -\hat r_{t+1}+\nu\mathbf1-s&=0,\nonumber\\
 \mathbf1^\top\pi_t^*=1,\quad\pi_t^*\ge0,\quad s&\ge0,\nonumber\\
 s_i\pi_{t,i}^*&=0\quad\text{for all }i.
\end{align}
These conditions are sufficient for global optimality and are
necessary here because the simplex has a strictly positive point
relative to its budget hyperplane\cite{boyd2004convex}.

\subsubsection{Feasibility under Simplex Constraints}

Define the nonempty, convex, compact feasible set
\begin{equation}
 \mathcal S=\{\pi\in\mathbb R^K:
                 \mathbf1^\top\pi=1,\ \pi\ge0\}.
\end{equation}
Continuity of $f_t$ therefore guarantees a constrained global
maximum even when $\Sigma_c$ is singular. Positive definiteness
of $\Sigma_c$ is sufficient for uniqueness.

A Euclidean projected-gradient ascent update is
\begin{equation}
\begin{split}
 \pi^{(k+1)}=\Pi_{\mathcal S}\bigl[\pi^{(k)}
   +\eta\{&\hat r_{t+1}\\
          &-2\lambda\Sigma_c(\pi^{(k)}-\pi_{t-1})\}\bigr].
\end{split}
\label{eq:app-projected-gradient}
\end{equation}
For $L=2\lambda\|\Sigma_c\|_2>0$, a constant step
$0<\eta\le1/L$ gives the standard smooth convex
projected-gradient guarantee: objective values converge to the
optimum and limit points are optimal. With a unique optimum, the
iterates converge to it. If $L=0$, the objective is linear and an
optimum places weight on components with the largest forecasted
return. This computational projection step is Euclidean; it is
distinct from the weighted projection characterizing the final
solution in~\eqref{eq:app-weighted-projection}.

Simplex projection can be implemented by sorting
\cite{duchi2008efficient}. For a vector $z$, order its components
$z_{(1)}\ge\cdots\ge z_{(K)}$ and let $\rho$ be the largest index
$j$ satisfying
\begin{equation}
 z_{(j)}>\frac{\sum_{i=1}^j z_{(i)}-1}{j}.
\end{equation}
Then
\begin{align}
 \tau&=\frac{\sum_{i=1}^{\rho}z_{(i)}-1}{\rho},\nonumber\\
 [\Pi_{\mathcal S}(z)]_i&=\max\{z_i-\tau,0\}.
\end{align}
This enforces both nonnegativity and the unit-sum budget.

\paragraph{Interpretation for Actuarial Risk}
An insurance application could interpret $\pi_t$ as an allocation
across exposure classes and $\hat r_{t+1}$ as forecasted marginal
benefit. Under that interpretation, the objective trades expected
benefit against allocation changes. It does not directly penalize
return volatility: that would require a separate return-risk model
or variance term. Forecast definitions, cost units, exposure
constraints, and effects on policyholders would need to be
established before applying this illustrative formulation.

\subsubsection{Certainty-Equivalent Return (CER)}

For a realized strategy return series $\{R_t\}_{t=1}^T$ with $T>1$,
define
\begin{align}
 \bar R&=\frac1T\sum_{t=1}^T R_t,\nonumber\\
 \sigma_R^2&=\frac1{T-1}\sum_{t=1}^T(R_t-\bar R)^2.
\end{align}
The sample mean--variance performance criterion is
\begin{equation}
 \widehat{\mathrm{CER}}_{\mathrm{MV}}
    =\bar R-\frac{\gamma}{2}\sigma_R^2,\qquad\gamma>0.
 \label{eq:app-sample-cer}
\end{equation}
It makes the risk-aversion parameter and return units explicit.
For normally distributed returns with population mean $\mu$ and
variance $\sigma^2$, this form is an exact certainty equivalent
under constant absolute risk-aversion utility
$u(r)=-\exp(-\gamma r)$, because
\begin{align}
 \mathbb E[u(R)]
   &=-\exp\{-\gamma\mu+\gamma^2\sigma^2/2\},\nonumber\\
 u(\mathrm{CER})=\mathbb E[u(R)]
   &\quad\Longrightarrow\quad
       \mathrm{CER}=\mu-\gamma\sigma^2/2.
\end{align}
Without these distributional and utility assumptions,
\eqref{eq:app-sample-cer} is a specified mean--variance criterion,
not a universal identity for expected utility. Higher values
express a preferred mean--variance tradeoff at a common $\gamma$
and measurement scale\cite{brandt2009portfolio}. An analogous
net-margin criterion could be defined for insurance, but it has
not been estimated from the recorded-claims experiments.

\subsection{Multi-Period Model Predictive Control (MPC)}

The one-period specification extends to a receding-horizon
allocation problem. At time $t$, let
$\hat r_{t+k+1\mid t}$ forecast the return following allocation
$\pi_{t+k}$, and hold the previous allocation $\pi_{t-1}$ fixed.
For horizon $N\ge1$, solve
\begin{equation}
\begin{split}
 \max_{\pi_t,\ldots,\pi_{t+N-1}}\quad
 \sum_{k=0}^{N-1}\bigl[&\pi_{t+k}^\top\hat r_{t+k+1\mid t}\\
 &-\lambda(\pi_{t+k}-\pi_{t+k-1})^\top\\
 &\qquad\Sigma_c(\pi_{t+k}-\pi_{t+k-1})\bigr]
\end{split}
\label{eq:app-mpc}
\end{equation}
subject to $\pi_{t+k}\in\mathcal S$ for $k=0,\ldots,N-1$.
The previous period's allocation supplies the initial condition.
Equivalently, the idealized adjustment control
$u_{t+k}=\pi_{t+k}-\pi_{t+k-1}$ gives the state update
$\pi_{t+k}=\pi_{t+k-1}+u_{t+k}$.

For fixed forecasts and $\Sigma_c\succeq0$, the objective is jointly
concave and the feasible set $\mathcal S^N$ is compact, so an
optimum exists. If $\Sigma_c\succ0$, the anchored sequence of
adjustment penalties is strictly convex in the full allocation
sequence, giving a unique optimum. Adjacent allocations remain
coupled through the adjustment costs.

Only the first allocation $\pi_t$ is implemented. At the next
period, the state and forecasts are refreshed and the optimization
is repeated, following the receding-horizon principle
\cite{rawlings2017mpc}. This is a conceptual model of rolling
allocation, not an empirically validated premium-adjustment policy.
A deployment-level application would additionally require a
justified state/wealth model, execution-cost estimates, and
operational constraints. No closed-loop stability or realized
performance result is claimed here.

\subsubsection{Closed-Form Solution under Identity Cost Matrix}

For the one-period special case $N=1$ with $\Sigma_c=I$,
\begin{equation}
 \pi_t^{\mathrm{uc}}
   =\pi_{t-1}+\frac1{2\lambda}\hat r_{t+1},
\end{equation}
and completing the square yields
\begin{equation}
 \pi_t^*=\mathop{\arg\min}_{\pi\in\mathcal S}
                   \|\pi-\pi_t^{\mathrm{uc}}\|_2^2
         =\Pi_{\mathcal S}(\pi_t^{\mathrm{uc}}).
\end{equation}
This Euclidean projection is exact for that one-period problem.
For $N>1$, the shared adjustment terms couple consecutive
allocations, so independently applying this expression at each
period does not generally solve~\eqref{eq:app-mpc}.

\subsubsection{Mean-Variance Utility and CER}

For a fixed return distribution, the mean--variance utility
$U=\mu-\gamma\sigma^2/2$ is the criterion used above. It must be
distinguished from its optimized value when exposure itself is
a decision variable. To illustrate, let a scalar $a\in\mathbb R$
scale an excess return with mean $\mu$ and variance $\sigma^2>0$:
\begin{align}
 U(a)&=a\mu-\frac\gamma2a^2\sigma^2,\nonumber\\
 U'(a)&=\mu-\gamma a\sigma^2,\nonumber\\
 a^*&=\frac{\mu}{\gamma\sigma^2},\nonumber\\
 U(a^*)&=\frac{\mu^2}{2\gamma\sigma^2}.
 \label{eq:app-optimized-utility}
\end{align}
The expression $\mu^2/(2\gamma)$ follows only after imposing unit
variance and permitting unconstrained scalar exposure. Replacing
population moments with sample moments gives a corresponding
plug-in estimate; it does not make
$\bar R^2/(2\gamma)$ equal to
$\bar R-\gamma\sigma_R^2/2$ for an arbitrary strategy. The
long-only simplex and multi-period constraints above also differ
from this scalar-exposure example.

\subsection{Alignment to Fairness-aware Risk Scoring}

The allocation problem illustrates a general design principle:
declare the objective, feasible decisions, and explicit constraints.
A related predictive-modeling specification can introduce a group
penalty,
\begin{equation}
 \min_\theta\;
   \mathcal L(\theta)
   +\alpha\,\operatorname{FairReg}(\theta;G)
   +\lambda_{\mathrm{reg}}\|\theta\|_2^2,
 \label{eq:app-fair-objective}
\end{equation}
where $G$ denotes audit-group membership, $\alpha\ge0$, and
$\lambda_{\mathrm{reg}}\ge0$. The learning regularization parameter
is distinct from the allocation-cost parameter $\lambda$.
The choice of penalty must identify the statistical comparison
and its relevance to the downstream decision
\cite{binns_fairness_ml}.

Convexity does not transfer automatically from a portfolio QP to
an arbitrary classifier. If $\mathcal L$ and
$\operatorname{FairReg}$ are convex in $\theta$, then
\eqref{eq:app-fair-objective} is convex. For an illustrative linear
score $s_\theta(x)=\theta^\top x$ and a binary group indicator
$g_i$, write $\bar g=n^{-1}\sum_i g_i$. An empirical covariance
surrogate is linear in $\theta$:
\begin{align}
 \widehat{\operatorname{Cov}}(G,s_\theta(X))
   &=\frac1n\sum_{i=1}^n(g_i-\bar g)\theta^\top x_i
     =a^\top\theta,\nonumber\\
 a&=\frac1n\sum_{i=1}^n(g_i-\bar g)x_i.
\end{align}
For $\varepsilon\ge0$, the constraint $|a^\top\theta|\le\varepsilon$ is an intersection
of two affine half-spaces, while $(a^\top\theta)^2$ is a convex
penalty. Such score-based surrogates motivate tractable fairness
constraints\cite{zafar2017constraints}; zero score covariance does
not establish independence, demographic parity of thresholded
predictions, or equalized odds.

Neural-network objectives and threshold-based group-rate penalties
are generally nonconvex. Statistical parity, equal opportunity,
and equalized odds must therefore be stated and evaluated directly
at the relevant decision threshold, with their tradeoffs made
explicit. Projecting onto a declared convex surrogate set can
enforce that surrogate; it cannot certify ethical acceptability or
fairness beyond the modeled assumptions. The proposed alignment
is a foundation for future evaluation, not a mitigation result of
the present experiments.

\subsection{Regression Volatility \& Calibration}

While the primary fairness audit concerns \texttt{CLAIM\_FLAG},
the \texttt{CLM\_AMT} model raises additional questions about
prediction error, conditional variability, and uncertainty.
The squared-residual variance model and conformalized interval procedure below are proposed
extensions; neither has been fitted or evaluated in this study. The supplemental
Gamma point predictor in Section~\ref{sec:supplement-results} estimates an amount mean
and does not validate these variance or interval procedures.

\paragraph{Motivation}
Unequal prediction reliability could affect groups differently if
amount estimates inform pricing, reserves, or review. The direction
and magnitude of harm depend on the actual decision rule; an
amount-prediction error is not itself a claim denial. Large RMSE
relative to MAE motivates residual investigation but does not
establish heteroskedasticity or its cause.

\paragraph{Model Calibration}
Assuming finite conditional second moments, for claimant observations write
\begin{equation}
 \epsilon_t=y_t-\hat y_t,
 \qquad
 \operatorname{Var}(Y\mid X=x,C=1)=\sigma^2(x).
\end{equation}
A secondary squared-residual model targets conditional prediction
error, which includes both variability and bias:
\begingroup\small
\begin{equation}
\begin{split}
 \mathbb E[\{Y-\hat y(x)\}^2\mid X=x,C=1]
 &=\sigma^2(x)\\
 &\quad+\{\mu_1(x)-\hat y(x)\}^2,
\end{split}
\end{equation}
\endgroup
where $\mu_1(x)=\mathbb E[Y\mid X=x,C=1]$ and the fitted predictor
is held fixed. Separating noise variance from estimation bias
requires additional assumptions and validation. Quantile regression
instead estimates conditional quantiles directly; it is not, by
itself, an estimator of $\sigma(x)$. Any post hoc adjustment should
be fitted without access to the final evaluation outcomes.

\paragraph{Quantile-Aware Adjustment}
Using global residual quantiles would give the proposed bounds
\begin{align}
 \hat y_t^{(\mathrm{lower})}&=\hat y_t+q_{0.025},\nonumber\\
 \hat y_t^{(\mathrm{upper})}&=\hat y_t+q_{0.975}.
\end{align}
Their width is the same for every observation:
\begin{equation}
 \hat y_t^{(\mathrm{upper})}-\hat y_t^{(\mathrm{lower})}
       =q_{0.975}-q_{0.025}.
\end{equation}
Consequently, this construction cannot reveal group differences
in mean interval width. Unadjusted empirical residual quantiles
also do not establish an exact finite-sample 95\% coverage guarantee.

A proposed adaptive alternative is split conformalized quantile
regression~\cite{romano2019cqr}. For a desired miscoverage
$\alpha\in(0,1)$, for example $\alpha=0.05$, fit ordered lower and
upper quantile functions $\hat q_L(x)\le\hat q_U(x)$ on training
claimants, targeting levels $\alpha/2$ and $1-\alpha/2$. On a
disjoint claimant calibration set of size $m\ge1$, compute
\begin{equation}
 e_i=\max\{\hat q_L(X_i)-Y_i,\;Y_i-\hat q_U(X_i)\}.
\end{equation}
Let $k=\lceil(m+1)(1-\alpha)\rceil$ and let $Q$ be the $k$th
smallest value in $e_1,\ldots,e_m,+\infty$. With
$Q_+=\max(0,Q)$, set
\begin{align}
 L(x)&=\hat q_L(x)-Q_+,\nonumber\\
 U(x)&=\hat q_U(x)+Q_+,\nonumber\\
 I(x)&=[L(x),U(x)].
\end{align}
The nonnegative adjustment conservatively enlarges the standard
conformal interval. If calibration observations and the new
claimant are exchangeable, with quantile fitting separate from
calibration, then
\begin{equation}
 \Pr\{Y_{\mathrm{new}}\in I(X_{\mathrm{new}})
                  \mid C_{\mathrm{new}}=1\}\ge1-\alpha.
\end{equation}
This guarantee is marginal over the calibrated claimant population;
it is not conditional on every feature value or audit group.
It also does not directly give an all-record loss interval.
Multiplying interval endpoints by a claim probability does not
establish such an unconditional guarantee.

\paragraph{Fairness Implication}
For an independent claimant evaluation set, define the mean width
and empirical coverage of group $g$ by
\begin{align}
 \widehat\Delta_g
   &=\frac1{n_g}\sum_{i\in\mathcal I_g}\{U(X_i)-L(X_i)\},
     \nonumber\\
 \widehat C_g
   &=\frac1{n_g}\sum_{i\in\mathcal I_g}
           \mathbf1\{Y_i\in I(X_i)\},
\end{align}
where $\mathcal I_g=\{i:G_i=g,C_i=1\}$ and $n_g=|\mathcal I_g|>0$.
The width estimates correspond to
$\Delta_g=\mathbb E[U(X)-L(X)\mid G=g,C=1]$.
Adaptive quantile functions allow widths to vary with the
predictors, but width differences alone do not establish unfairness.
They can reflect differences in conditional variability, model
error, or sample support. Coverage and width should therefore be
evaluated together with group counts and uncertainty. Narrower
intervals are not preferable when they under-cover, and equal
widths do not establish equitable treatment. These diagnostics
would inform subsequent model and governance review; they are
not reported as completed interval experiments here.

\subsection{Counterarguments \& Competing Ethical Frameworks}

While the proposed standards have support across major ethical traditions, credible counterpositions deserve separate consideration. The following arguments are objections to particular design choices, not claims that every member of a philosophical school endorses the same policy. They provide checks on overly prescriptive governance and clarify the justification for the proposed standards.

\paragraph{Data Minimalism and Libertarian Consent}
A libertarian or contractarian objection emphasizes voluntary exchange and freedom from interference, and may resist a requirement to obtain new affirmative consent for every downstream use. On this view, a sufficiently informed agreement could authorize a range of purposes. The objection does not establish that bundled or ambiguous terms are voluntary and understood. Our response is to examine whether an individual can comprehend, refuse, and meaningfully challenge the arrangement~\cite{reidenberg2016_ambiguity}. Data minimization---limiting collection and retention---should also be distinguished from minimizing an institution's obligations. Hypothetical agreement and the value created by processing cannot resolve those questions without evidence about the actual relationship.

\paragraph{Market Rationality and Opt-Out Systems}
Proponents of market-based governance may favor an opt-out system when the costs of obtaining fresh permission are high and data use is expected to improve efficiency or pricing. This is a consequentialist argument if it evaluates consequences for all affected parties. Its force depends on how benefits, privacy costs, exclusion, and the burden of opting out are measured; insurer profit alone is an incomplete welfare objective~\cite{mill1863utilitarianism}. Our response requires an explicit account of who benefits, who bears risks, and whether the available choice is usable. Where those effects are unknown, the favorable balance cannot be assumed.

\paragraph{Procedural Fairness vs. Group Parity}
An objection to demographic or error-rate parity holds that relevant risk differences can justify different treatment, and that mechanically equalizing group rates may obscure individual circumstances or worsen another dimension of performance. This concern reflects substantive disagreements about what constitutes a relevant difference and what institutions owe to their members~\cite{binns_fairness_ml}. Insurance research distinguishes direct and indirect uses of protected information, while fairness incompatibility results qualify the set of simultaneously attainable statistical goals~\cite{lindholm2022pricing,chouldechova2017fair,kleinberg2017tradeoffs}. Our response is to justify the decision, harm model, and selected comparison explicitly. Predictive usefulness alone does not settle permissibility, and a statistical gap alone does not establish its cause or the appropriate remedy.

\paragraph{Innovation Chilling and Governance Fatigue}
Strict committees, audit trails, and approval steps can consume resources and delay useful deployment. A critic may favor proportionate monitoring and post-deployment accountability over identical predeployment controls for every use. This objection warrants attention: a burdensome procedure with no responsible owner or capacity to act can become ceremonial. Our response is to scale review to the consequence of error, the uncertainty of the evidence, and the reversibility of the decision, while maintaining documented ownership and routes to correction~\cite{tabassi2023airmf,naic2023bulletin}. The frequency and effectiveness of review should be evaluated, including both avoided harms and operational costs.

These perspectives do not invalidate the standards, but they show why implementation requires reasons rather than a checklist. Addressing them transparently can strengthen stakeholder dialogue and calibrate the scope of intervention. Normative disagreement remains even when the predictive calculations are correct.

\subsection{Fairness Metrics by Age Group}
\label{sec:appendix-fairness}

This audit uses the CatBoost predictions from the shared-partition primary
evaluation. Observed, unimputed age defines four right-closed intervals:
$(0,25]$, $(25,40]$, $(40,60]$, and $(60,100]$. These numerical intervals
replace the source notebook's life-stage names in the displayed results;
the boundaries themselves are unchanged. Missing age is reported as a
separate data-quality category. There are no held-out observed ages outside
these intervals; an empty or undefined outcome denominator would be reported
as undefined, rather than assigned a zero rate.

Let $\widehat C$ be the predicted recorded-occurrence label at threshold 0.5
and $G$ the audit group. Define
\begin{align}
S_g&=\Pr(\widehat C=1\mid G=g),\nonumber\\
\pi_g&=\Pr(C=1\mid G=g),\nonumber\\
T_g&=\Pr(\widehat C=1\mid C=1,G=g),\nonumber\\
F_g&=\Pr(\widehat C=1\mid C=0,G=g).
\end{align}
Here $S_g$ is the predicted-positive or selection rate, $\pi_g$ is recorded
claim prevalence, $T_g$ is TPR, $F_g$ is FPR, and $\mathrm{FNR}_g=1-T_g$.
Selection denotes a positive occurrence classification; its consequence for
an insurance benefit has not been specified. Conditioning on the two outcome
states gives
\begin{equation}
S_g=\pi_g T_g+(1-\pi_g)F_g.
\label{eq:selection-decomposition}
\end{equation}
Thus a selection-rate difference combines prevalence and conditional error
behavior. This identity helps separate what is observed from a judgment
about the acceptability of an institutional action.

\begin{table*}[ht]
\caption{Primary CatBoost audit using observed age. Prevalence, selection, TPR,
and FPR are percentages; brackets give pointwise Wilson 95\% intervals.
Missing age is reported separately and excluded from the known-age gap in
Equation~\eqref{eq:equalized-odds-gap}.}
\label{tab:age}
\centering\small
\begin{tabular}{@{}lrrrrcc@{}}
\toprule
Age interval & $n$ & Recorded claims & Prevalence & Selection & TPR [95\% CI] & FPR [95\% CI] \\
\midrule
$(0,25]$ & 36 & 23 & 63.9 & 63.9 & 82.6 [62.9, 93.0] & 30.8 [12.7, 57.6] \\
$(25,40]$ & 881 & 275 & 31.2 & 26.2 & 52.0 [46.1, 57.8] & 14.5 [11.9, 17.6] \\
$(40,60]$ & 2070 & 469 & 22.7 & 14.3 & 39.9 [35.5, 44.4] & 6.9 [5.7, 8.2] \\
$(60,100]$ & 101 & 31 & 30.7 & 22.8 & 51.6 [34.8, 68.0] & 10.0 [4.9, 19.2] \\
Missing & 3 & 2 & 66.7 & 33.3 & 50.0 [9.5, 90.5] & 0.0 [0.0, 79.3] \\
\bottomrule
\end{tabular}
\end{table*}

Table~\ref{tab:age} reports the different denominators underlying the rates.
The $(0,25]$ group has 36 records and 23 positive labels, compared with 2,070
records and 469 positives in $(40,60]$. Their prevalences are 63.9\% and
22.7\%. TPR is $19/23=82.6\%$ (95\% interval 62.9--93.0\%) in the
first group and $187/469=39.9\%$ (35.5--44.4\%) in the second. Corresponding
FNRs are 17.4\% and 60.1\%; the $(25,40]$ and $(60,100]$ FNRs are 48.0\%
and 48.4\%. The missing-age estimates depend on only two positives and one
negative and do not support stable comparative conclusions.

\paragraph{Disparity Ratios}
Across the four known-age groups, the observed maximum-to-minimum
selection-rate ratio is approximately 4.45 and the TPR ratio is approximately
2.07. These descriptive ratios do not test discrimination. Difference-based
summaries avoid division by a near-zero reference rate, but still depend on
the chosen groups and their sampling uncertainty.

For clarity, define the domain of the reported gap explicitly as
\[
\mathcal G_{\mathrm{known}}
=\{(0,25],(25,40],(40,60],(60,100]\}.
\]
For this summary, every maximum and minimum is taken over
$g\in\mathcal G_{\mathrm{known}}$:
\begin{equation}
\begin{aligned}
&\Delta_{\mathrm{EOdds}}(\mathcal G_{\mathrm{known}})\\
&\quad=\max\left\{\begin{aligned}
&\max_{g\in\mathcal G_{\mathrm{known}}}T_g
 -\min_{g\in\mathcal G_{\mathrm{known}}}T_g,\\
&\max_{g\in\mathcal G_{\mathrm{known}}}F_g
 -\min_{g\in\mathcal G_{\mathrm{known}}}F_g
\end{aligned}\right\}.
\end{aligned}
\label{eq:equalized-odds-gap}
\end{equation}
All reported gap values substitute empirical group rates for the population quantities $T_g$ and $F_g$ in Equation~\eqref{eq:equalized-odds-gap}. The missing-age category is excluded from this known-age summary and
reported separately because it is not an age interval and has only three
observations. At threshold 0.5, the gap is 0.4274 for CatBoost, 0.1346 for
logistic regression, 0.3184 for Random Forest, and 0.4084 for MLP.
The prevalence baseline has gap zero because it predicts no positives at
this threshold and has recall zero. Equalized odds compares TPR and FPR;
statistical equal opportunity compares TPR~\cite{hardt2016opportunity}.

\begin{table}[ht]
\caption{Sensitivity to the group domain at threshold 0.5. The second
column uses Equation~\eqref{eq:equalized-odds-gap}; the third also includes
the three missing-age records. This diagnostic does not endorse ranking
models using that very small category.}
\label{tab:domain-sensitivity}
\centering\small
\begin{tabular}{@{}lrr@{}}
\toprule
Model & Known age & Including Missing \\
\midrule
Logistic regression & 0.1346 & 0.6129 \\
Random Forest & 0.3184 & 0.3184 \\
CatBoost & 0.4274 & 0.4274 \\
MLP & 0.4084 & 0.6397 \\
\bottomrule
\end{tabular}
\end{table}

Table~\ref{tab:domain-sensitivity} illustrates why the domain cannot be left
implicit. Logistic regression and MLP each predict both positive labels in
the missing-age category as positive, giving TPR $2/2=1$ there. Including
that category changes their maximum-group gaps to 0.6129 and 0.6397,
respectively. The result identifies sensitivity to a small denominator,
rather than a reliable reversal of an ethical model ranking.
Section~\ref{sec:supplement-results} reports the paired known-age gap
uncertainty, threshold sensitivity, and repeated-split diagnostics.

The audit supports decision-specific examination of group errors. A higher
predicted claim rate is not inherently favorable; its consequence depends on
the action taken. Neither an error gap nor a SHAP attribution identifies
causal discrimination. Threshold changes, constrained fitting, and other
interventions require a justified objective and separate evaluation. Prices,
valid claim approvals, and effects of appeals are not observed here, so this
audit does not measure equitable access to those outcomes.

\paragraph{Construction and proof of the simultaneous sensitivity bounds}
Let $\mathcal{J}$ index model, known-age group, and rate type
(TPR or FPR), so $J=|\mathcal{J}|=16$. For each $j$, let $Z_j$ be the
success count and $n_j$ its positive- or negative-label denominator. Assume,
for the fixed rate family and fixed fitted prediction functions, conditional
on the observed stratum sizes, that
$Z_j\sim\operatorname{Binomial}(n_j,\vartheta_j)$. This is a sampling
assumption, not an authenticated property of the supplied records. Dependence
between the two models' predictions on the same records is allowed.

For family error probability $a=0.05$, set $d=a/J$ and write
$B^{-1}_{u,v}(q)$ for a beta-distribution quantile with shape parameters
$u,v$. The equal-tailed Clopper--Pearson limits are
\[
L_j=
\begin{cases}
0,&Z_j=0,\\
B^{-1}_{Z_j,n_j-Z_j+1}(d/2),&Z_j>0,
\end{cases}
\]
\[
U_j=
\begin{cases}
1,&Z_j=n_j,\\
B^{-1}_{Z_j+1,n_j-Z_j}(1-d/2),&Z_j<n_j.
\end{cases}
\]
If a denominator is zero, $[0,1]$ is uninformative; a zero rate is not assigned.
Every denominator in the present 16-rate family is positive. Binomial-tail
inversion gives
$\Pr\{\vartheta_j\notin[L_j,U_j]\}\le d$~\cite{clopper1934confidence}.
Consequently,
\[
\Pr\{\exists j\in\mathcal{J}:\vartheta_j\notin[L_j,U_j]\}
\le \sum_{j\in\mathcal{J}}d=a.
\]
This union bound requires no independence among the interval estimates.
The word ``exact'' concerns the binomial finite-sample coverage construction;
discreteness can make its coverage conservative, and the sampling assumptions
are not thereby verified.

For one model and one rate type, consider the range
$R=\max_g\vartheta_g-\min_g\vartheta_g$ over the four groups. Within the
rectangle $\vartheta_g\in[L_g,U_g]$, its sharp lower and upper limits are
\[
\ell_R=\max\{0,\max_g L_g-\min_g U_g\},
\]
\[
u_R=\max\{0,\max_{g\ne h}(U_g-L_h)\}.
\]
For the lower limit, if all intervals overlap, choosing a common value gives
range zero. Otherwise every interval intersects
$[\min_g U_g,\max_g L_g]$; choosing values in those intersections attains
range $\max_g L_g-\min_g U_g$. For the upper limit, every ordered difference
$\vartheta_g-\vartheta_h$ is bounded by $U_g-L_h$ for distinct groups.
Choosing the maximizing pair at those endpoints attains the bound. Excluding
$g=h$ prevents the width of one rate interval from being mistaken for a
between-group range.

For model $m$, the equalized-odds gap is the maximum of its TPR and FPR
ranges, as defined in Equation~\eqref{eq:equalized-odds-gap}. Therefore set
\[
\begin{aligned}
\ell_m&=\max\{\ell_{m,\mathrm{TPR}},\ell_{m,\mathrm{FPR}}\},\\
u_m&=\max\{u_{m,\mathrm{TPR}},u_{m,\mathrm{FPR}}\}.
\end{aligned}
\]
On the same simultaneous-coverage event, both model gaps lie in these bounds
and their difference lies in
\[
[\ell_{\mathrm{CB}}-u_{\mathrm{LR}},\,
  u_{\mathrm{CB}}-\ell_{\mathrm{LR}}].
\]
No further multiplicity adjustment is needed for these deterministic
consequences of the same event. The bounds are sharp over the unrestricted
rate rectangle, not necessarily over additional joint restrictions that a
specific population and fitted models might impose. They do not exploit the
paired dependence to obtain a narrower confidence region. The inclusion
argument needs neither unique extremal groups nor differentiability of the
range functional, including at population ties. It remains conditional on
the binomial assumptions and does not repair unverified record independence,
retrospective data reuse, or target-population identification.
In particular, conditioning on a retrospectively chosen model or analysis
does not establish the binomial sampling laws: the 16-rate adjustment is not
a coverage guarantee for the entire model- and analysis-selection process,
and it does not account for training variability.

\section*{Data and Code Availability}

The author obtained the supplied dataset through the
Carnegie Mellon University (CMU) 46-898 course handout.
A content-equivalent public distribution is identified
in \cite{xiaomengsun2018_car_insurance}. The original
collection conditions, population, observational unit,
and applicable reuse permissions remain unverified.

The computational workflow, model specifications,
software dependencies, partition records, aggregate
results, and verification procedures are documented
in the retained versioned research materials.

The supplied CSV's SHA-256 fingerprint is
\begin{center}
\texttt{\small
59815ca5e8ddbb9260e8c2df0483a53db9}\\
\texttt{\small
cb125c1929a20f65a6d39726aae2b3}
\end{center}
The two printed lines form one 64-character digest.

The public distribution has a different raw-file
fingerprint despite its normalized content match.
A version-specific format adapter was developed
to reconstruct the supplied representation and
verify its fingerprint.

The research code, implementation specifications,
aggregate computational results, and supporting
reproducibility documentation are retained by the author
and are available upon reasonable request via email
(\href{mailto:mlwu@andrew.cmu.edu}{\texttt{mlwu@andrew.cmu.edu}}),
subject to applicable intellectual property, privacy,
and data-use restrictions. These materials are not
publicly distributed with this preprint.

Raw data, individual predictions, source-row indices,
candidate identifiers, and serialized models are
not redistributed with this manuscript.

\section*{Acknowledgment}

The author expresses her sincere gratitude to Dr. Derek Leben
of the Tepper School of Business at Carnegie Mellon University
for his insightful instruction, intellectual encouragement,
and thoughtful feedback throughout the Ethics \& AI course
(46-898). His teaching provided the philosophical foundation
and inspiration for the development of this research,
particularly in connecting quantitative evidence with
normative ethical reasoning. The author remains solely
responsible for the analysis, interpretations, and conclusions
presented in this work.
\begingroup
\let\footnotesize\small
\raggedright
\bibliographystyle{IEEEtran}
\bibliography{bib/proposal}
\endgroup
\end{document}